\pdfoutput=1
\documentclass[reprint,superscriptaddress,preprintnumbers,amsmath,amssymb,aps,prd,tightenlines,longbibliography,nofootinbib]{revtex4-2}

\usepackage{fontawesome5}
\usepackage{aas_macros}
\usepackage{graphicx}
\usepackage[dvipsnames]{xcolor}
\usepackage{amsmath,amssymb,bm,subdepth,mathtools}
\usepackage[colorlinks=true
,urlcolor=blue
,anchorcolor=blue
,citecolor=blue
,filecolor=blue
,linkcolor=red
,menucolor=blue
,linktocpage=true
,pdfa=true
]{hyperref}

\newcommand{\sigmav}{\ensuremath{\langle \sigma v \rangle}}

\defcitealias{Totani:2025fxx}{Totani25}
\newcommand{\Totani}{\citetalias{Totani:2025fxx}}
\defcitealias{Cholis:2021rpp}{Cholis+22}
\newcommand{\CholisDiffuse}{\citetalias{Cholis:2021rpp}}
\defcitealias{Cholis:2026rba}{Cholis+26}
\newcommand{\CholisCocoon}{\citetalias{Cholis:2026rba}}
\defcitealias{Fermi-LAT:2012edv}{Ackermann+12}
\newcommand{\AckermannDiffuse}{\citetalias{Fermi-LAT:2012edv}}
\defcitealias{Chang:2018bpt}{Chang+18}
\newcommand{\Chang}{\citetalias{Chang:2018bpt}}

\begin{document}
\title{
The Fermi 20\,GeV Excess Does Not Trace Dark Matter Annihilation
}

\author{Joshua~W.~Foster}
\affiliation{Department of Physics, University of Wisconsin-Madison, Madison, WI 53706, USA}

\author{Kailash~Raman}
\affiliation{Theory Group, Lawrence Berkeley National Laboratory, Berkeley, CA 94720, USA}
\affiliation{Leinweber Institute for Theoretical Physics, University of California, Berkeley, CA 94720, USA}

\author{Nicholas~L.~Rodd}
\affiliation{Theory Group, Lawrence Berkeley National Laboratory, Berkeley, CA 94720, USA}
\affiliation{Leinweber Institute for Theoretical Physics, University of California, Berkeley, CA 94720, USA}

\author{Benjamin~R.~Safdi}
\affiliation{Theory Group, Lawrence Berkeley National Laboratory, Berkeley, CA 94720, USA}
\affiliation{Leinweber Institute for Theoretical Physics, University of California, Berkeley, CA 94720, USA}

\author{Eve~Schoen}
\affiliation{Theory Group, Lawrence Berkeley National Laboratory, Berkeley, CA 94720, USA}
\affiliation{Leinweber Institute for Theoretical Physics, University of California, Berkeley, CA 94720, USA}

\begin{abstract}
A $\sim$20\,GeV gamma-ray excess recently reported at high latitudes in the Fermi-LAT survey has been claimed to trace the morphology of dark matter (DM) annihilation, representing a possible discovery of $\sim$TeV particle DM.
We confirm the existence of this excess and find that while it appears robust to a variety of systematic tests -- most importantly the choice of diffuse background model for Milky Way continuum emission -- it does not have a spatial morphology consistent with that expected from DM annihilation.
We show that the excess has features strongly correlated with the Fermi bubbles: it extends north and south of the Galactic center, but not along the plane, and is much brighter in the south, with the asymmetry largely tracking the bubbles' southern cocoon.
This conclusion is reached by analyzing the data in subregions and also by deforming the morphology of the DM annihilation template using a Fourier--Bessel expansion and Gaussian process models; we test against hundreds of diffuse models, including a custom model we develop that realizes performance similar to the Fermi-LAT Collaboration's data-driven Galactic diffuse model while preserving sensitivity to large-scale unmodeled components.
We find that a DM excess at high latitudes is in mild ($\sim$2.5$\sigma$) tension with a Galactic center constraint, although this tension can be alleviated if the DM distribution has a $\sim$kpc-scale core.
While the excess may point to an exciting new structure in non-thermal emission from the Milky Way, potentially associated with the Fermi bubbles, our work suggests it does not originate from particle DM.
\end{abstract}

\maketitle

Totani~\cite{Totani:2025fxx} (hereafter \Totani{}) recently reported evidence for a large-scale continuum excess of gamma rays, peaking around 20\,GeV, in the data collected by the Fermi Large Area Telescope (LAT), with a spatial morphology consistent with dark matter (DM) annihilation in the Milky Way's halo.
This excess has gathered attention because of the possibility that it points to $\sim$TeV-mass particle DM, and has motivated a range of models to explain the flux~\cite{Murayama:2025ihg,Jho:2025iah,Nomura:2026ntp,Hoskinson:2026cdp,Yamashita:2026pmz,Yamashita:2026ump,Yoshimatsu:2026gff,Nomura:2026qyq,Le-Yaouanc:2026djt}, although naive DM interpretations appear in tension with null observations from dwarfs~\cite{Fermi-LAT:2016uux,McDaniel:2023bju,Circiello:2026inp} (though see Ref.~\cite{Berlin:2025fwx}) and antiprotons in AMS-02~\cite{Wang:2025zth}.
References~\cite{Stenhouse:2026nve,Cholis:2026rba,Abazajian:2026zgg} have confirmed the excess, but disagree on its interpretation.
For instance, Ref.~\cite{Stenhouse:2026nve} found the excess consistent with sub-TeV DM annihilation, whereas Ref.~\cite{Cholis:2026rba} (hereafter \CholisCocoon{}) attributed the excess to previously unmodeled structure in the Fermi bubbles.
Reference~\cite{Abazajian:2026zgg} found that the amplitude of the excess varied by up to a factor of $\sim$2 with the choice of background model, that it appeared brighter in the southern Galactic hemisphere, and that a DM interpretation did not appear consistent across different regions of the sky.
In this work, we confirm the existence of the ``Totani25 excess'' across a variety of Galactic diffuse emission models, but building on prior works we show that the spatial morphology of the excess is in strong tension with the signal arising from particle DM annihilation.
While we do not claim to identify a definitive origin for the excess, our analyses suggest that it shares morphological similarities to the Fermi bubbles.

The Totani25 excess sits alongside two other large-scale emission components that have already been discovered by Fermi in the inner Milky Way: the Galactic center excess (GCE)~\cite{Goodenough:2009gk,Hooper:2010mq,Abazajian:2012pn,Hooper:2013rwa,Gordon:2013vta,Daylan:2014rsa,Calore:2014xka,Fermi-LAT:2015sau,Fermi-LAT:2017opo} and the Fermi bubbles~\cite{Su:2010qj,Fermi-LAT:2014sfa}.
The precise origin of both features remains undetermined~\cite{Abazajian:2010zy,Lee:2015fea,Leane:2020nmi,List:2025qbx,Crocker:2010dg,Guo:2011eg,Yang:2022jck,Sarkar:2024mjm}, and the stakes are high: the GCE may yet prove to be powered by particle DM annihilations.
The GCE peaks around 2\,GeV in $E^2 d\Phi/dE$, with $\Phi$ the flux, and extends from $\sim$$0.5$\,GeV to at least 10\,GeV~\cite{Daylan:2014rsa,Calore:2014xka,Linden:2016rcf,DiMauro:2021raz,DiMauro:2026fnp}.
It is consistent with DM annihilation to {\it e.g.} $b \bar b$ with a near-thermal annihilation cross section~\cite{Daylan:2014rsa,Calore:2014nla,Abazajian:2014fta,Steigman:2012nb}, but it could also arise from a population of millisecond pulsars~\cite{Abazajian:2010zy,Abazajian:2012pn,Gordon:2013vta,Lee:2015fea,Bartels:2015aea,Macias:2016nev,Bartels:2017vsx} or from mismodeling of the Galactic diffuse emission in the inner Galaxy~\cite{Carlson:2014cwa,Petrovic:2014uda,Gaggero:2015nsa,Cholis:2015dea,Fermi-LAT:2015sau}.
See Ref.~\cite{Murgia:2020dzu} for a review of the GCE.

\begin{figure*}
\centering
\includegraphics[width=0.98\textwidth]{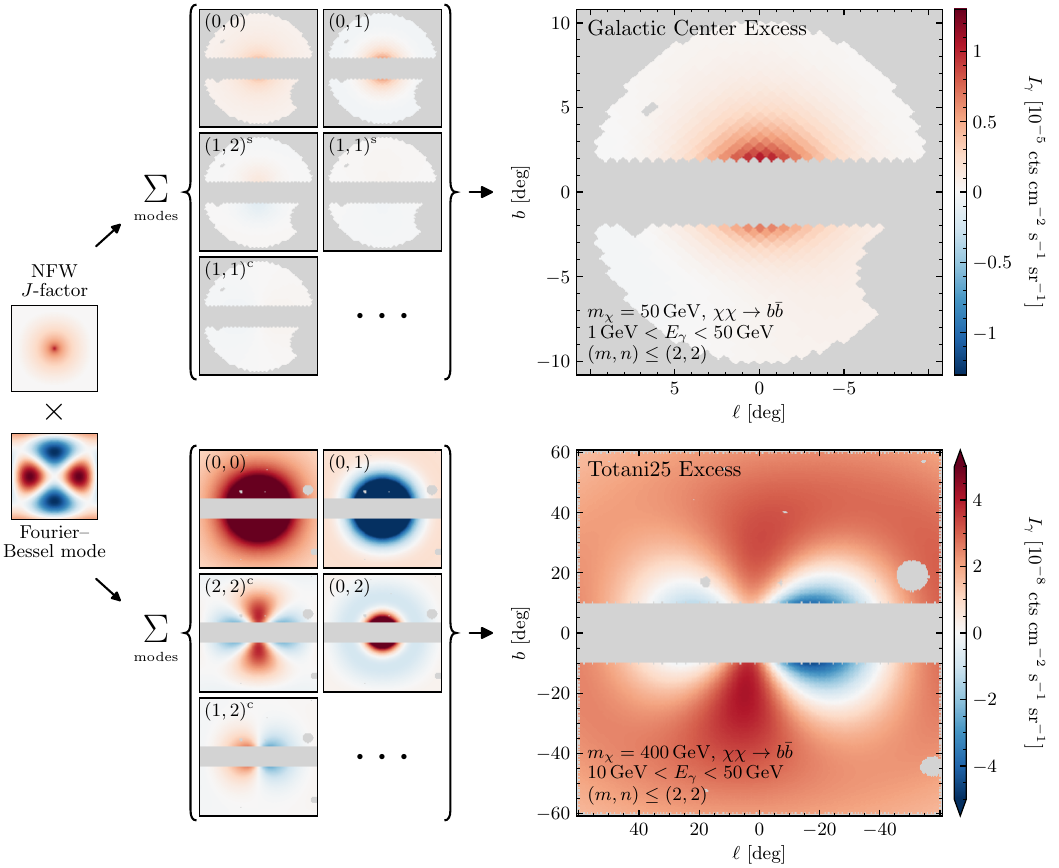}
\vspace{-0.2cm}
\caption{An analysis of the stability of the GCE (top) and Totani25 excess (bottom) under the inclusion of spatial modulations to an initial DM annihilation map.
The GCE is analyzed in a region around the Galactic center ($r<10^{\circ}$, $|b|>2^{\circ}$) and over energies from 1--50\,GeV.
Background models include gas, inverse Compton, point-source, and isotropic spatial templates.
We then search for an excess, modeled with the spectrum of 50\,GeV DM annihilating to $b\bar{b}$.
To study the stability of the excess' morphology, we add modulations formed by multiplying the NFW $J$-factor map by a Fourier--Bessel basis on the region (as depicted on the left), including azimuthal orders up to $m\leq 2$ and radial orders $n\leq 2$.
In the middle, we show the five templates that absorb the most flux, labeled by $(m,n)$ with $c$ and $s$ indicating the cosine and sine modes.
On the right, we show the sum of all components, demonstrating that up to this order, the excess emission roughly maintains an NFW-like morphology with some north-south asymmetry.
We repeat this analysis for the Totani25 excess, moving to a high-latitude region of $10^{\circ}<|b|<60^{\circ}$ and $|\ell|<60^{\circ}$.
We add background templates for the Fermi bubbles and Loop~I, limit photon energies to 10--50\,GeV, and fix the signal spectrum to that of 400\,GeV DM.
The resulting map deviates strongly from an NFW, with the brightest emission coincident with the southern cocoon~\cite{Su:2012gu,Fermi-LAT:2014sfa,Cholis:2026rba}.
By default, the gas and inverse Compton emission are described by Model~J, introduced in this work, but similar morphologies emerge for the GCE and Totani25 excess if we adopt the background model used in the original analysis of \Totani{}.
}
\vspace{-0.5cm}
\label{fig:morph_map}
\end{figure*}

The Fermi bubbles are large features that extend to tens of degrees away from the Galactic plane roughly symmetrically about the Galactic center in the north and south directions~\cite{Su:2010qj,Fermi-LAT:2014sfa}.
They are thought to have emerged from an energetic event near the Galactic center, {\it e.g.} from a burst of star formation in the inner Galaxy~\cite{Crocker:2010dg,Crocker:2011en,Lacki:2013zsa,Crocker:2014fla,Sarkar:2015xta} or jet activity from Sgr A$^*$ in the past~\cite{Guo:2011eg,Guo:2011ip,Yang:2012fy,Yang:2022jck}, though the exact process responsible for the energetic outflow~\cite{Zubovas:2011py,Zubovas:2012bn,Cheng:2011xd,Mou:2014pea,Sarkar:2024mjm} and the leptonic versus hadronic origin of the gamma rays~\cite{Crocker:2010dg,Mertsch:2011es,Fujita:2013jda,Fermi-LAT:2014sfa} are unknown.
The Fermi bubbles have counterpart candidates in the radio~\cite{Carretti:2013sc}, microwave~\cite{Finkbeiner:2003im,Dobler:2007wv,Planck:2012opn}, and X-ray~\cite{Su:2010qj,Kataoka:2013tma,Predehl:2020kyq} bands.
In gamma rays, the energy spectrum within the bubbles is nearly constant in $E^2 d\Phi/dE$ from $\sim$1--100\,GeV~\cite{Su:2010qj,Fermi-LAT:2014sfa}.
More specifically, the measured spectrum is $d\Phi/dE \sim E^{-1.9}$~\cite{Fermi-LAT:2014sfa}.
The emission within the bubbles is not uniform, however.
A region of enhanced emission in the southern bubble, referred to as the cocoon, was identified in Ref.~\cite{Su:2012gu} and confirmed by the Fermi-LAT Collaboration~\cite{Fermi-LAT:2014sfa}, with a fainter northern counterpart along the same axis~\cite{Balaji:2018rwz}.
Whether the cocoons are intrinsic to the bubbles or have a separate origin remains debated~\cite{Su:2012gu,Crocker:2022aml,Eckner:2024vep,Cholis:2026rba}.

We find that the Totani25 excess appears to be highly correlated with the Fermi bubbles, suggesting that its physical origin could be intertwined with that of the bubbles and, most importantly, not with annihilating DM, though we stop short of claiming that the Totani25 excess can be fully explained by existing bubbles templates or simple modifications to them.
As a first test of this claim, we perform a template-based analysis of the Fermi data where the Totani25 excess emission is given freedom to adjust its large-scale morphology away from that expected from annihilating DM.
In this work, we allow for such flexibility by modulating the DM annihilation template with either a Fourier--Bessel mode expansion or a flexible Gaussian process (GP) map.
The results from these tests, one example provided in Fig.~\ref{fig:morph_map}, are striking: with the additional freedom of Fourier--Bessel modes, the DM annihilation template, which is initially generated assuming a Navarro--Frenk--White (NFW) profile~\cite{Navarro:1995iw,Navarro:1996gj}, morphs into a template that has visual similarities with the Fermi bubbles.
In contrast, we show that performing this test on the GCE leads to a robust result, where the modulated DM annihilation template continues to be approximately spherically symmetric and monotonically increasing towards the Galactic center.

In the case of the GCE, which has its peak emission near the Galactic center as generically expected for DM annihilation, it is well established that the primary systematic uncertainty is the astrophysical diffuse emission.
A classic example of this is the study in Ref.~\cite{Calore:2014xka}, where it was shown that key properties of the GCE were robust and relatively stable across different analysis choices and background models.
Here we perform a similar study for the Totani25 excess.
Given the enormous challenges of modeling the innermost regions of the Galaxy, by moving to higher latitudes the Totani25 excess may naively appear to represent a trade of signal-to-noise in favor of a heightened robustness to systematic uncertainties.
The truth is more complex: these outer regions require us to confront uncertainties in key backgrounds such as the Fermi bubbles and the large-scale inverse Compton (IC) emission that arises from cosmic-ray electrons upscattering the interstellar radiation fields throughout the Galaxy.
We study the excess' properties across a large suite of background models, which include variations in the Fermi bubbles and also a new diffuse emission model developed explicitly for this work.
Across these models, we find that the Totani25 excess is a robust feature of the high-energy sky.

We organize our discussion as follows.
Section~\ref{sec:methods} begins with a detailed description of our adopted Fermi dataset, together with the models we use to describe it and the methods we use to do so.
Results from a series of spatial analyses of the Totani25 excess appear in Sec.~\ref{sec:results_spatial}, highlighting that the excess is robust against the choice of diffuse model but does not have the spatial morphology expected from DM annihilation.
In Sec.~\ref{sec:Bubble_Interplay}, we explore the interplay between the Totani25 excess and the Fermi bubbles; in doing so, we scrutinize the claim in \CholisCocoon{} that the excess can be essentially attributed to a modified bubbles template, concluding that we cannot reproduce that claim.
Section~\ref{sec:GC_consistency} explores the consistency between a DM interpretation of the Totani25 excess and the Galactic center, finding that there is a mild tension between the two.
Our final thoughts are left to Sec.~\ref{sec:conclusions}.

We present additional technical details and extended results in our appendices, organized as follows.
Appendix~\ref{app:diffuse_gof} evaluates the quality of fit across the various Galactic diffuse emission models considered in this work, finding that our custom diffuse model, Model~J, is best suited for searches for large-scale unmodeled diffuse emission components.
In App.~\ref{app:revisit_ABC}, we revisit a previous high-latitude analysis from Ref.~\cite{Chang:2018bpt}, hereafter \Chang{}, that found no significant excess under a specific choice of diffuse emission modeling.
We find similar results to that work under comparable analysis choices, and find that their choice to free the diffuse model to vary independently in subregions can absorb the Totani25 excess.
Model~J, mentioned above, is presented in full technical detail in App.~\ref{app:modelJ}.
Appendix~\ref{app:extended_morph} presents extended morphology tests of the Totani25 excess reinforcing its lack of robustness as a DM signal.
Finally, in App.~\ref{app:GP}, we provide technical details on the construction of a Gaussian process modeling procedure we use in Secs.~\ref{sec:results_spatial} and~\ref{sec:Bubble_Interplay} to extract the morphology of the Totani25 excess and Fermi bubbles.

\section{Data and Templates}
\label{sec:methods}

In this section, we describe our dataset, models, and inference methods.
The Fermi data selection and reduction are described in Sec.~\ref{sec:data_selection}.
The full set of templates we use to describe the data, including a large suite of diffuse models with one developed explicitly for this work, is outlined in Sec.~\ref{sec:templates}.
Lastly, in Sec.~\ref{sec:likelihoods}, we describe the likelihoods and analysis procedures underpinning the inferences drawn in this work.

\subsection{Fermi Data Selection}
\label{sec:data_selection}

We reduce 923 weeks of Pass 8 Release 3 Fermi gamma-ray data.
This corresponds to almost eighteen years of data collected between 4 August 2008 and 9 April 2026.
We restrict to photons corresponding to the \texttt{ULTRACLEANVETO} event class, the top PSF quartile (PSF3) event type, and those passing the recommended quality cuts \texttt{DATAQUAL>0}, \texttt{LATCONFIG==1}, and zenith angle $< 90^\circ$.
We bin the data into forty logarithmically spaced energy bins between 200\,MeV and 2\,TeV and spatially into \texttt{HEALPix}~\cite{Gorski:2004by} maps with \texttt{nside=128}.

We study the resulting Fermi dataset in two principal regions of interest (ROIs), along with subregions of these ROIs for systematic tests.
The first principal ROI is chosen to exactly match \Totani{}, and contains Galactic longitudes $|\ell| \leq 60^\circ$ and latitudes $10^\circ \leq |b| \leq 60^\circ$.
(Hereafter, we refer to this ROI as the Totani25 ROI, or, given its exclusion of the Galactic plane, as a high-latitude region.)
Our second principal region, fully disjoint from the first, includes a circle around the Galactic center, $r < 10^\circ$, and further restricts to $|b| \geq 2^\circ$ to avoid the brightest part of the Galactic plane.
This region is where DM annihilation should be brighter -- indeed, this is where the GCE can be brightly detected -- although that expectation can be altered by the presence of a cored DM profile, as we discuss in Sec.~\ref{sec:GC_consistency}.

Beyond the above choices, in all analyses we account for point sources through a combination of masking and modeling, using a point-source template constructed from the 4FGL-DR4 Fermi-LAT source catalog~\cite{Ballet:2023qzs} at the provided best-fit normalization for each source.
To construct the point-source mask, we sum this template over energy bins from 200\,MeV to 2\,TeV and mask the pixels in which its predicted photon counts exceed 1/200 of the counts in its brightest pixel over the full sky, so that the mask is energy-independent.\footnote{We tested the use of an energy-dependent point-source mask constructed by following the same procedure within each analysis energy bin.
Using the energy-dependent mask instead of the energy-independent mask modifies the DM-associated extracted fluxes between 1 and 50\,GeV, the energy range relevant for our results, by 1.5\% at most and produces no qualitative effects on our conclusions.}
We additionally mask each extended source in 4FGL-DR4 with a disk of radius twice the semi-major axis of its spatial model.
After applying both masks, we sum the point-source template and the extended-source templates into a single template, which models the source emission in the unmasked pixels.

\subsection{Spatial Templates}
\label{sec:templates}

The primary analysis strategy used throughout this work is template fitting: we fit a linear combination of pixelated spatial maps with free normalization parameters to the Fermi counts data, with a Poisson likelihood, in each energy bin independently (see Ref.~\cite{Safdi:2022xkm} for a review).
This is the foundational step in our procedure and we therefore consider a large set of models and also flexible variations on top of them.
The full description of all models considered is provided in this subsection.

\vspace{0.2cm}
\noindent {\bf Preexisting Diffuse Emission Models.}
%
The large majority of the photons in the Fermi data can be accounted for by Galactic diffuse emission.
This includes the decay of neutral pions produced from inelastic collisions of cosmic-ray nuclei with interstellar gas, bremsstrahlung from cosmic-ray electrons on the same gas, and IC scattering of the interstellar radiation field by cosmic-ray electrons.
In our work we take two strategies for modeling these backgrounds.
First, we make use of or reproduce 211 diffuse emission models from the literature, which we discuss here.
Second, as we discuss next, we construct our own dedicated diffuse emission model, which we refer to as Model~J.
We scan over this ensemble of diffuse emission models to assess the impact of systematic diffuse mismodeling, though we note that this is a limited assessment of systematics given the large correlations between these model variants.
The relative quality of fit of all the diffuse models we consider is discussed in App.~\ref{app:diffuse_gof}; see, in particular, Fig.~\ref{fig:diffuse_nlls}.

Beginning with the existing diffuse models, the diffuse background is modeled using the \texttt{GALPROP} code for cosmic-ray transport and diffuse emission~\cite{Moskalenko:1997gh,Strong:1998pw,Porter:2021tlr}, which is the standard approach for providing physically motivated diffuse-emission models.
In practice, accurately modeling the diffuse emission is challenging, with significant uncertainties that lead us to consider a set of two hundred and eleven \texttt{GALPROP}-generated diffuse models developed for studying the gamma-ray sky.

The first 128 models were constructed in Ref.~\cite{Fermi-LAT:2012edv}, hereafter \AckermannDiffuse{}.
The models coarsely vary the cosmic-ray source distributions (supernova remnants, the pulsar distributions of Refs.~\cite{Lorimer:2006qs} and~\cite{Yusifov:2004fr}, and OB stars), halo half-heights (4, 6, 8, and 10\,kpc), halo radii (20 and 30\,kpc), the HI spin temperature (150\,K and the optically thin limit), and two $E(B-V)$ cuts on the dust-traced gas (2 and 5\,mag).
All models are generated with diffusive reacceleration and a diffusion coefficient tuned to the local cosmic-ray data for each choice.
The next 80 are the models of Ref.~\cite{Cholis:2021rpp}, hereafter \CholisDiffuse{}, developed as part of a detailed campaign studying the GCE.
(The \CholisDiffuse{} models were only produced for $|b|,|\ell|<30^{\circ}$; we regenerate each of the models over the full sky to ensure they can be applied in the Totani25 ROI.)
These models vary the diffusion coefficient ($D_0 = 2$ to $40\times10^{28}$\,cm$^2$\,s$^{-1}$ at 4\,GV) and its rigidity index ($\delta = 0.30$ to 0.50), the Alfv\'en speed (0 to 50\,km\,s$^{-1}$), the presence of convection, the halo half-height (3 to 10\,kpc at a radius of 20\,kpc), the source distribution (supernova remnants or pulsars) and the Galactic magnetic field.
We regenerate each of these 208 models (those from \AckermannDiffuse{} and \CholisDiffuse{}) using \texttt{GALPROP} v54 (the version used in the original construction of the models), with the most up-to-date published parameter files and gas maps, on a common all-sky grid of $0.25^\circ$ resolution at 31 energies from 43\,MeV to 1.4\,TeV.\footnote{Seven of the \CholisDiffuse{} models use a spin temperature of 125\,K.
The quarter-degree HI rings they were run with are not distributed, so these seven use the half-degree 125\,K HI and CO rings shipped with \texttt{GALPROP} v54 instead; the other 73, like the 128 models of \AckermannDiffuse{}, use the quarter-degree rings of that same reference.}

The remaining three models are Models A, B, and C of Ref.~\cite{Fermi-LAT:2014ryh}.
These models were generated by the Fermi-LAT Collaboration using an internal, modified version of \texttt{GALPROP}; as they cannot be produced by any publicly available distribution, we use the published diffuse maps without modification.
These models make identical assumptions regarding gas maps and radiation fields, but differ nontrivially in their treatment of cosmic-ray sources and propagation.
Model~A injects nuclei and electrons with a pulsar-like source distribution~\cite{Lorimer:2006qs} and propagates them with a diffusion coefficient and reacceleration strength that are constant throughout the Galaxy, in a 5\,kpc halo.
Model~B adds to A a population of electron-only sources concentrated near the Galactic center with a hard injection spectrum.
Model~C uses a more centrally peaked source distribution and lets the diffusion coefficient and Alfv\'en speed vary with Galactocentric radius and height, following the regular and random magnetic field strengths, in an 8\,kpc halo, which flattens the cosmic-ray gradient and raises the emissivity of the outer Galaxy.
Models A, B, and C were previously used as alternative foregrounds in a search for annihilating DM in the Milky Way halo in \Chang{}, where an apparent halo-like excess was found with Models A and C but not with Model~B.
We revisit the analysis of \Chang{} and its comparison with that of \Totani{} in App.~\ref{app:revisit_ABC}, finding that \Chang{}'s choice to float diffuse model parameters independently in subregions within their high-latitude ROI allows Model B to absorb the excess present in the data.

From each \texttt{GALPROP} model, we obtain three all-sky maps for emission associated with IC radiation, $\pi^0$ decay, and bremsstrahlung.
We forward model each as appropriate for our data selection using the \texttt{Fermitools} and combine the $\pi^0$ decay and bremsstrahlung maps.
In our analyses, we then fit the combined map and the IC map with independent normalizations in each energy bin.

The above set of diffuse models includes that used in \Totani{} to originally identify the excess.
Specifically, that work used the diffuse model designated \texttt{Lorimer\_z6kpc\_R30kpc\_Ts150K\_EBV2mag}, taken from \AckermannDiffuse{}.
We refer to this as the Totani25 diffuse model in what follows, while emphasizing it is part of the Ackermann set.

\vspace{0.2cm}
\noindent {\bf Model~J: A Custom Pass 8 Diffuse Model.}
%
The official Fermi \texttt{p8r3} diffuse model (see Ref.~\cite{Fermi-LAT:2019yla} and the associated technical note~\cite{Fermi-LAT:2019IEM}) provides a better fit to the Fermi data than any of the \texttt{GALPROP} models considered in this work (see App.~\ref{app:diffuse_gof} and Fig.~\ref{fig:diffuse_nlls}), partly because it fits various gas and IC subcomponents to the data independently instead of as a single full-sky map.
However, \texttt{p8r3} is inadequate for identifying new sources of diffuse emission, such as the Totani25 excess, for two reasons.
First, \texttt{p8r3} is constructed through a sequential fit of diffuse emission components to the data, fitting several maps to different regions of the gamma-ray sky at each stage and freezing their normalizations before the next fitting stage.
As discussed further in App.~\ref{app:revisit_ABC}, freezing the relative normalizations of model components using a fit to the data can absorb diffuse signals injected into the data, rendering it demonstrably unreliable for the analysis of large-scale components.
Second, \texttt{p8r3} explicitly contains a non-negative ``patch'' built from the smoothed residuals of its own fit, with a broken power-law spectrum fit along each line of sight on a coarse grid, in a region covering the Fermi bubbles, Loop~I, the GCE, and part of the Galactic plane.
This data-driven treatment risks absorbing signals of potential interest into the diffuse map.

To circumvent these issues while allowing the same level of modeling freedom as \texttt{p8r3}, we fit a similar set of gas and IC emission subcomponents, allowing the templates to co-vary with our other templates, including those for DM-halo-like emission.
We refer to this model throughout this work as ``Model~J,'' and suggest it should be considered a variant of \texttt{p8r3} more appropriate for analyzing large-scale diffuse emission.
In total, Model~J comprises 32 spatial templates, namely 20 gas templates (eight HI and nine CO Galactocentric ring templates, a template for high-velocity HI clouds, and two templates derived from Planck dust maps that account for gas traced by neither line), ten IC ring templates computed with \texttt{GALPROP}, and mission-averaged Sun and Moon templates.
Each template is assigned its own nuisance parameter, a normalization that is varied independently of all the others in each energy bin, so that the relative contributions of the gas and IC subcomponents are set by the data rather than fixed in advance.
As described, this corresponds to a large amount of freedom in the diffuse model: thirty-two templates to be fit per energy bin.
Therefore, to limit degeneracies, in each ROI we tie each ring that is predicted to contribute less than 2\% of the observed 1--50\,GeV counts to neighboring rings of the same type and drop the non-ring templates ({\it e.g.}, Sun and Moon templates) below this threshold, leaving seven independent Model~J nuisance parameters per energy bin in the Totani25 ROI and nine in the Galactic center ROI.
Our full procedure for generating Model~J and reducing its degrees of freedom is detailed in App.~\ref{app:modelJ} and the model itself is publicly available \href{https://github.com/joshwfoster/ModelJ}{here \faGithub}.

\vspace{0.2cm}
\noindent {\bf Bubbles, Loop~I, and Isotropic Emission.}
%
There are three more large-scale diffuse emission backgrounds we include separately in the template fits.
The first is the large-scale emission associated with the Fermi bubbles.
Unless otherwise specified, we model them using the template as defined in the original study of Ref.~\cite{Su:2010qj}, although in Sec.~\ref{sec:Bubble_Interplay} we consider variations on this, including the modified bubbles template of \CholisCocoon{}.
The conventional approach for modeling the bubbles is to treat them as spatially flat features with edges derived from residual maps.
However, the structure of the bubbles remains an open question.
Models predict that they may brighten at the edges or center, and this itself could be an energy-dependent statement~\cite{Fujita:2013jda,Hooper:2013rwa,Mertsch:2011es}.
Looking closely at the data at high energies, where the bubbles can appear more prominently over backgrounds given their hard spectrum, highlights certain features in the bubbles morphology.
One feature that appears clearly is the southern cocoon, as well as the fainter northern cocoon.
These cocoons are regions of enhanced emission within the bubbles, though it remains debated whether these are intrinsic features of the bubbles~\cite{Fermi-LAT:2014sfa,Su:2012gu} or have a separate origin.
One proposed alternative is that the brighter southern cocoon is associated with millisecond pulsars in the Sagittarius dwarf spheroidal galaxy~\cite{Crocker:2022aml, Eckner:2024vep}.
Broadly, the exact structure and origin of both the bubbles and cocoons remain open questions.

The second diffuse component is that associated with Loop~I; to describe it we use the geometric model of Ref.~\cite{Wolleben:2007pq}, which includes two shells, referred to as Loop Ia and Ib.
We combine the two shells into a single template using the relative brightness of each shell in Ref.~\cite{Wolleben:2007pq} to fix the relative normalization.
We verified that the flux absorbed by the DM template is not qualitatively modified by allowing the two shells to float independently.
Lastly, to account for unresolved extragalactic emission we include an isotropic template in our fits.

\vspace{0.2cm}
\noindent {\bf Dark Matter Annihilation.}
%
The templates above describe background emission from the Milky Way and extragalactic sources, but our primary interest is possible emission associated with DM annihilation in the Milky Way.
The differential photon flux from DM annihilation in the Galaxy is determined as follows:
\begin{equation} \label{eq:DM_Flux}
\!\frac{d\Phi}{dE}(E,\psi) = \frac{\sigmav}{8\pi m_{\chi}^2}\frac{dN}{dE} J(\psi),\;
J(\psi)=\int ds\,\rho_\chi^2(s,\psi).
\end{equation}
Here $d\Phi/dE$ is measured in [cts\,GeV$^{-1}$\,s$^{-1}$\,cm$^{-2}$\,sr$^{-1}$] and is a function of both the photon energy, $E$, and a set of angular coordinates, $\psi$.
It is determined by particle properties of DM, including the velocity-weighted annihilation cross section $\sigmav$, the DM mass $m_\chi$, and the spectrum of photons produced per annihilation $dN/dE$, which we compute using \texttt{PPPC4DMID}~\cite{Cirelli:2010xx}.

The directional dependence of the flux can be attributed to the variable distribution of the DM density $\rho_\chi$ throughout the Galaxy.
What matters for DM annihilation is the density-squared along the viewed direction, encoded by the $J$-factor~\cite{Bergstrom:1997fh}, $J(\psi)$, in Eq.~\eqref{eq:DM_Flux}, which involves an integral along the observed line-of-sight coordinate, $s$.
Unless otherwise noted, we compute the $J$-factor assuming an NFW profile~\cite{Navarro:1995iw,Navarro:1996gj} for the density distribution, given by
\begin{equation} \label{eq:NFW}
\rho_\chi(r) = \frac{\rho_s}{(r/r_s)(1+r/r_s)^{2}},
\end{equation}
with $r$ the Galactocentric distance, $r_s$ the scale radius, and $\rho_s$ an overall normalization.
Throughout we take $r_s = 21\,$kpc and fix $\rho_s$ by requiring a local DM density $\rho_{\chi}(8\,\mathrm{kpc}) = 0.42\,\mathrm{GeV}\,\mathrm{cm}^{-3}$.
These are the \textit{Via Lactea II} halo parameters~\cite{Kuhlen:2008aw,Pieri:2009je} adopted in \Totani{}, so that our DM template matches the one used to identify the excess, and they are consistent with the local DM density in the solar neighborhood~\cite{Read:2014qva,deSalas:2020hbh} and rotation curve data in the outer Galaxy~\cite{Iocco:2015xga,deSalas:2019pee}.
The angular distribution of the $J$-factor then determines the spatial template we adopt for DM.
Note that we also perform systematic tests using a cored DM profile, where the profile follows the NFW profile for $r > r_\mathrm{core}$ and is then constant for smaller radii.

Throughout this work, when displaying fluxes, $\Phi$, we always normalize to the average value across our fiducial ROI for the Totani25 excess, $10^\circ<|b|<60^\circ$ and $|\ell|<60^\circ$, with point and extended sources masked.
We retain this convention even for fits performed in other regions; for those, we reweight the prediction by the ratio of average $J$-factors between the regions.
This is done so that a meaningful comparison can always be made between flux predictions.
When showing spatial maps, as in Fig.~\ref{fig:morph_map}, we instead show the unscaled intensity, which is the flux integrated over the energy range of interest, and represented by $I_{\gamma}$, measured in [cts\,cm$^{-2}$\,s$^{-1}$\,sr$^{-1}$].

\subsection{Likelihood-Based Template Analyses}
\label{sec:likelihoods}

We analyze the data given the ensemble of templates using a Poisson likelihood-based approach.
By default, we perform our fits independently in each energy bin, determining the best-fit normalization of each template using a binned Poisson likelihood as a function of the observed count data, $D_i$, and template normalizations, $\bm{\theta}_i$, in each energy bin, $i$.
Throughout the procedure, we allow the template normalizations to float negative; although the physical flux from any emission component should be positive, a significantly negative normalization can indicate mismodeling.
Within each bin, our model hypothesis is that the pixelized data, $d_i^p$, is described by a linear combination of templates that predicts an expected pixel-wise photon count of $\mu_i^p = \sum_{t} \theta_{t,i}\,T_{t,i}^p$.
Here, $p$ indexes the spatial pixels and $t$ indexes the templates included in the fit.
In particular, $T_{t,i}^p$ labels the templates that are in general a function of position and energy.
We combine the data and model prediction through the Poisson likelihood,
\begin{equation} \label{eq:likelihood_def}
\mathcal{L}_i(D_i | \bm{\theta}_i) = \prod_p \frac{(\mu_i^p)^{d_i^p}e^{-\mu^p_i}}{d_i^p!}.
\end{equation}
The product over $p$ is taken over all spatial pixels within the ROI.

When we consider the Fourier--Bessel modulated templates, as in Fig.~\ref{fig:morph_map}, or the GP approach, we perform a joint fit across energy bins, fitting a single normalization across energy bins for each modulated or GP template, with a relative normalization fixed by the assumed spectrum.
The distinction is that for the Fourier--Bessel approach, described further in Sec.~\ref{sec:FB}, the spatial freedom is fixed by the chosen set of basis functions.
The GP, by contrast, is a flexible spatial map with priors on its smoothness and correlations specified by the kernel (see Sec.~\ref{sec:GP_excess}).
In both cases, all templates that are not modulated by Fourier--Bessel modes or modeled with a GP retain an independent normalization in each energy bin.

Using the appropriate combination of Eq.~\eqref{eq:likelihood_def} across the relevant energy bins, we optimize the negative log-likelihood (NLL) with the \texttt{MIGRAD} algorithm in \texttt{Minuit}~\cite{James:1975dr}, a local optimizer.
A local optimizer is sufficient since the expected number of counts is linear in our model parameters, including when tying template normalizations across energy bins.
The Poisson NLL therefore has a positive semi-definite Hessian for positive expected counts and every local minimum is a global minimum.
In certain fits, the maximum-likelihood solution predicts zero expected counts in some pixels.
Since the Poisson likelihood is undefined for negative expected counts, in these cases we use a Newton's method optimizer with a smooth penalty term enforcing non-negative expected counts in every pixel.
This penalty is progressively weakened during optimization such that the model parameters converge to the true, non-penalized optimum.

As a first application of the formalism, we can quantify the relative goodness of fit of the new Model~J diffuse model.
To provide a fair accounting of the quality of fit, we need to account for the additional freedom Model~J has to describe the Fermi data.
Accordingly, rather than simply showing the relative maximum log-likelihood achieved between models, we instead show the change in a metric that penalizes models with a greater number of fit parameters, namely the Akaike information criterion (AIC)~\cite{Akaike:1974vps},
\begin{equation} \label{eq:AIC}
{\rm AIC} = 2k - 2\ln \mathcal{L},
\end{equation}
where $k$ denotes the number of floated parameters in a given fit.
By this criterion, excepting \texttt{p8r3},\footnote{The AIC overstates the performance of \texttt{p8r3}, which is generated from a large number of parameters fit to the Fermi data.
We cannot refit those parameters, so we count the model as a single parameter per energy bin.} Model~J provides the best fit in the high-latitude region over 1--50\,GeV across all the models we consider, improving the fit relative to the Totani25 diffuse model by $\Delta {\rm AIC} \simeq 3{,}300$.
If instead we focus on higher energies where the excess is observed, specifically 10--50\,GeV, then Model~J improves over the Totani25 diffuse model by $\Delta {\rm AIC} \simeq 23$.
We note, however, that in the high-energy range, there exists another diffuse model that improves the fit by $\Delta {\rm AIC} \simeq 4$ relative to Model~J.
A more detailed discussion of diffuse model quality of fits is provided in App.~\ref{app:diffuse_gof}.
Since Model~J is the best-fitting diffuse model over 1--50\,GeV, and close to the best when restricting to above 10\,GeV, we use it as our benchmark diffuse model throughout this work.

\section{Asphericity of the Totani25 excess}
\label{sec:results_spatial}

In this section, we demonstrate that the Totani25 excess does not realize the spherically symmetric spatial morphology conventionally expected for annihilating DM.
We begin in Sec.~\ref{sec:reproduce_excess} by reproducing the original analysis and detection of an excess at energies around $20\,$GeV.
We then demonstrate deviations from the expected spatial morphology with: (i) a north-south asymmetry test in Sec.~\ref{sec:NS}, (ii) Fourier--Bessel modulation of the NFW template in Sec.~\ref{sec:FB}, and (iii) GP modeling of the excess morphology in Sec.~\ref{sec:GP_excess}.
A further study of the consistency of the excess across subregions is provided in App.~\ref{app:subregions}.

\subsection{Reproducing the 20\,GeV Excess}
\label{sec:reproduce_excess}

\begin{figure}
\centering
\includegraphics[width=0.49\textwidth]{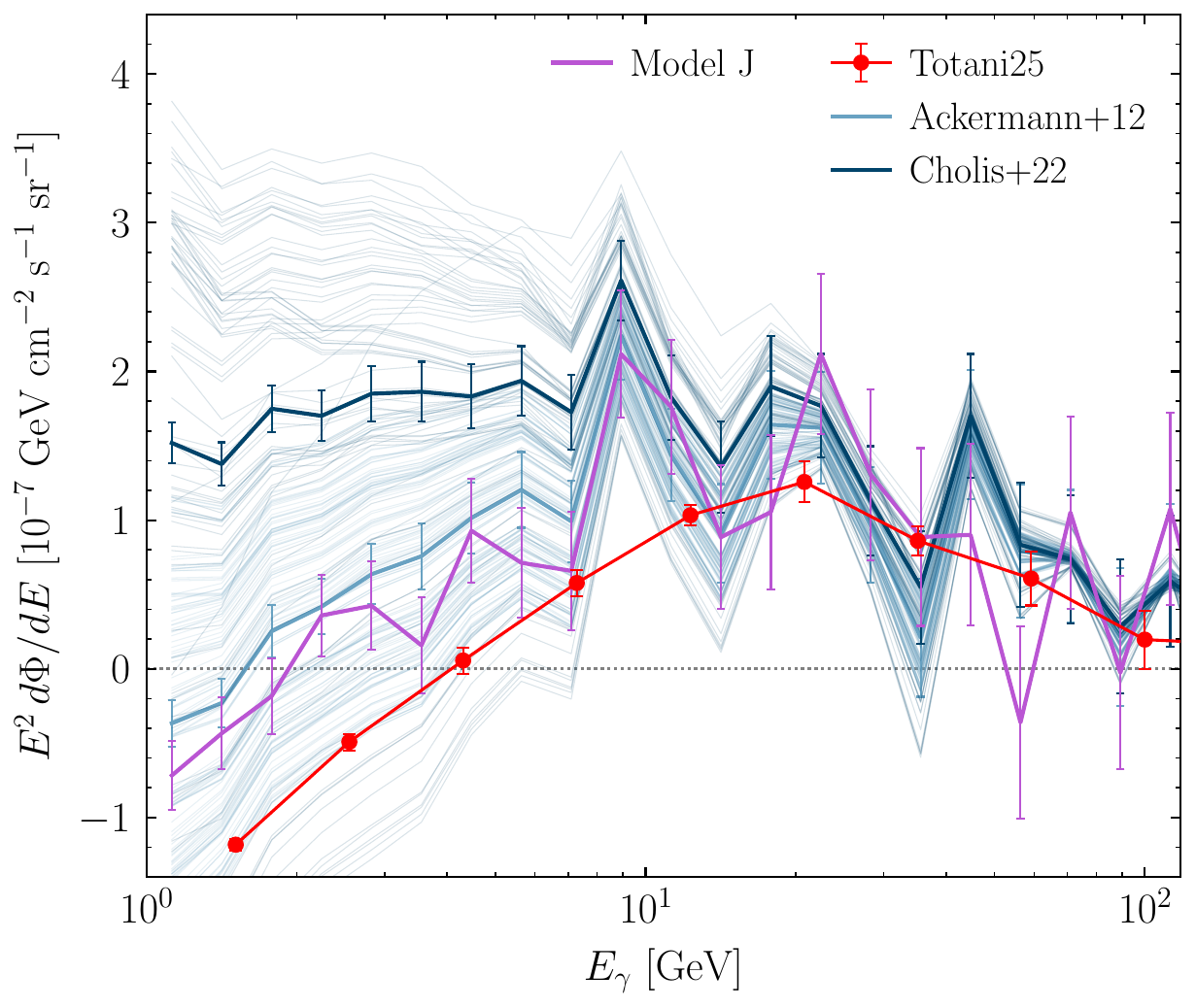}
\vspace{-0.7cm}
\caption{The spectrum of the Totani25 excess across 209 diffuse models, as compared with that derived in \Totani{} shown in red (specifically, the flat bubbles result taken from the center panel of Fig.~15 in that work).
The fluxes are those associated with an NFW $J$-factor template in our fits, and we show results for the 128 models from \AckermannDiffuse{} and the 80 models from \CholisDiffuse{}, with the median curves shown more prominently.
We also show results derived using Model~J.
An excess around 20\,GeV is a robust feature across diffuse models, although there is considerable variation, most prominently at lower energies.
As discussed in Sec.~\ref{sec:templates}, throughout this work whenever we plot a fitted DM spectrum, the flux corresponds to the model prediction averaged over the Totani25 ROI ($|\ell| < 60^\circ$ and $10^\circ < |b| < 60^\circ$).
}
\vspace{-0.5cm}
\label{fig:diffuse_specs}
\end{figure}

In this subsection we fit the background templates and an NFW $J$-factor signal template to the data in the region where the Totani25 excess was identified, then examine the flux assigned to the DM component.
We repeat this procedure over the ensemble of diffuse background models described in the previous section.
The results are shown in Fig.~\ref{fig:diffuse_specs}.
The presence of a signal over the range 10--50\,GeV is robust across the range of diffuse models that we test.
We also show a comparison with the result from the original analysis in \Totani{}.
Specifically, we show the result obtained there from a fit with a flat bubbles model, which is closer to our approach.
The spectra are loosely consistent around the peak, although there is a considerable deviation at lower energies.

For each of the two sets of diffuse models, \AckermannDiffuse{} and \CholisDiffuse{}, Fig.~\ref{fig:diffuse_specs} shows the spectrum obtained with every model in the set as a faint line, together with the median over the set in bold.
The median is taken independently in each energy bin, so it need not correspond to the spectrum of any single diffuse model.
The spread of the faint lines provides an indication of the systematic uncertainty from the choice of diffuse model.
We show the two medians separately because the sets lead to systematically different fluxes below $\sim$10\,GeV, with the \CholisDiffuse{} median remaining positive and the \AckermannDiffuse{} median turning negative at the lowest energies; above 10\,GeV, where the Totani25 excess peaks, the two medians agree within their uncertainties.
(We use the same convention for the medians in figures that follow, such as Fig.~\ref{fig:NS_spectra}.)

Figure~\ref{fig:diffuse_specs} demonstrates that the Totani25 excess is a robust feature across our diffuse models.
We can also ask about the significance of its detection.
This is studied in detail in App.~\ref{app:diffuse_gof}, where we demonstrate there is a negative correlation between the quality of fit for the diffuse model and the preference for the Totani25 excess.
Nevertheless, there are no diffuse models where the preference for an excess vanishes.
We quantify the significance of the excess through a test statistic (TS), defined as the difference in $2 \ln \mathcal{L}$ between a model with and without a DM template; the likelihood is computed using Eq.~\eqref{eq:likelihood_def}.
Focusing on the 10--50\,GeV range, the TS for the excess using Model~J is $\simeq$$48.7$, whereas the lowest TS across the suite of diffuse models is $\simeq$$27.1$.
The detection of the excess is therefore always statistically significant: understanding it is a question of systematics.

\subsection{North-South Asymmetry Test}
\label{sec:NS}

\begin{figure}
\centering
\includegraphics[width=0.49\textwidth]{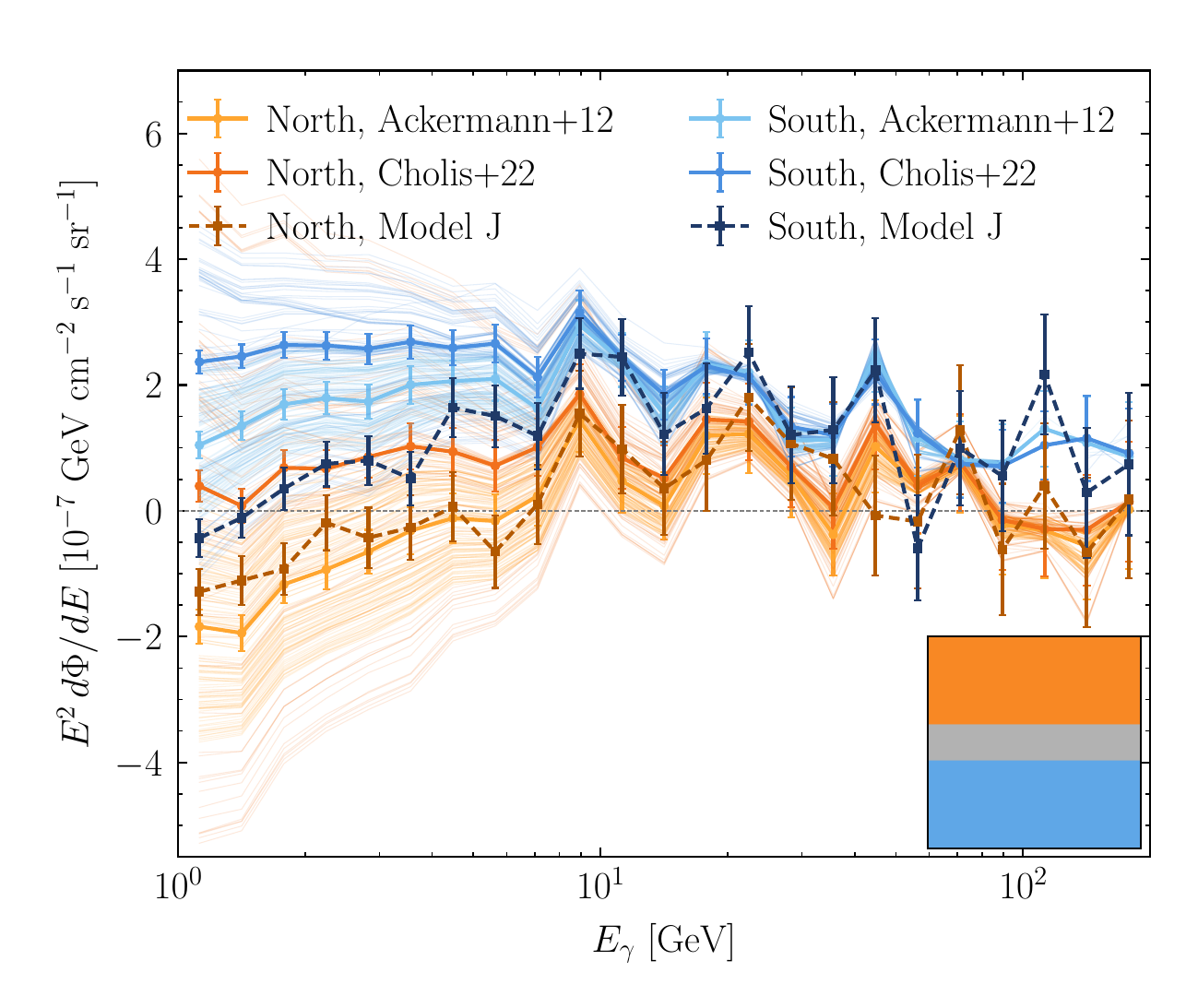}
\vspace{-0.8cm}
\caption{The flux attributed to the DM template when the Totani25 ROI is analyzed in the northern and southern hemispheres separately; the two regions are indicated in the inset.
We show results for all models from \AckermannDiffuse{} and \CholisDiffuse{} (with the median bolded), as well as for our custom Model~J.
For a robust DM signal in the presence of systematically controlled backgrounds we would expect the fluxes across the regions to be consistent.
Instead, we find that the southern flux is larger, by a factor near two at 20\,GeV.
}
\vspace{-0.5cm}
\label{fig:NS_spectra}
\end{figure}

A simple subdivision of the Totani25 ROI is to analyze northern and southern high-latitude regions individually.
Specifically, we repeat the analysis of Sec.~\ref{sec:reproduce_excess} in the north, $10^\circ<b<60^\circ$, and in the south, $-60^\circ<b<-10^\circ$, in both cases with $|\ell|<60^\circ$.
Although background models vary across hemispheres, the DM annihilation signal should be symmetric.
The results of this test are shown in Fig.~\ref{fig:NS_spectra}.
An excess at 20\,GeV is visible in both hemispheres, but it is brighter in the south.
At 20\,GeV (which we determine from the average of the results from our energy bins centered at 17.8 and 22.4\,GeV), the ratio of the flux in the south/north is $1.9\pm 0.7$ for the median \AckermannDiffuse{} spectrum and $1.6 \pm 0.5$ for the median \CholisDiffuse{} spectrum.
For Model~J it is $1.6 \pm 0.8$.
Although each of these ratios is individually only around $1\sigma$ from unity at this energy, the southern flux lies above the northern flux in all seven of our energy bins between 10 and 50\,GeV, for both median spectra and for Model~J.

We can quantify the asymmetry between the northern and southern fluxes by computing in each energy bin, $i$, the signed significance of the difference between the two fluxes, $z_i=\left(\Phi_{{\rm north},i} - \Phi_{{\rm south},i} \right)/\sqrt{\sigma_{{\rm north},i}^2 +\sigma_{{\rm south},i}^2}$, and combining $n$ energy bins into the statistic $A=\sum_i z_i/\sqrt{n}$.
Assuming Gaussian errors, the statistic $A$ follows a standard normal distribution under the null hypothesis that the true northern and southern fluxes are equal in each bin.
Combining the 17 energy bins from 1--50\,GeV, we compute $A=-5.9$, {\it i.e.} the southern flux is larger than the northern flux at the $\sim$$5.9\sigma$ level with Model~J.
For eight \CholisDiffuse{} diffuse models, the asymmetry is either less significant than with Model~J or the northern hemisphere has a larger flux than the southern hemisphere; however, these eight models are among the 15 worst-fitting diffuse models in the north, south, and full ROI fits.

One can ask what drives this asymmetry.
We show in App.~\ref{app:cocoon} (summarized in Sec.~\ref{sec:Bubble_Interplay}) that it could be partly driven by the presence of a prominent southern cocoon in the Fermi bubbles, which is not captured by our flat bubbles model (see Fig.~\ref{fig:cocoon_NS}).
However, if one performs a broader change of the bubbles template, such as adopting the full set of new models proposed in \CholisCocoon{} (which include a southern cocoon, northern cocoon, and ``inner bubbles'' templates), we find that the northern DM flux is also driven towards zero or negative values, making it difficult to interpret any asymmetry.
Ultimately we do not have a full accounting of the origin of the asymmetry and can only note it is not what would be expected of DM.

In App.~\ref{app:subregions} we study further subdivisions of the Totani25 ROI.
We find that when the NFW template is floated independently in 18 Cartesian tiles (Fig.~\ref{fig:cartesian_tiles}), the excess is most significant in the three central southern tiles, further supporting the north-south asymmetry findings.
Across five north-south symmetric subregions (Fig.~\ref{fig:ccw_rois}), the DM template normalization between 10 and 50\,GeV is lowest in the western wedge towards the plane, defined by $|b|<|\ell|$ and $\ell < 0$, where it is consistent with zero; this is also consistent with {\it e.g.} Fig.~\ref{fig:morph_map}.

\subsection{Fourier--Bessel Modulations}
\label{sec:FB}

The tests above suggest that the Totani25 excess deviates from the simple rotationally symmetric prediction of a DM-like template.
However, since it appears to be a robustly present emission component of the data, we can ask what spatial structure the emission would move towards if given the freedom to adjust.
We test this by introducing spatially flexible templates that can be used to extract the preferred shape of the signal, given some assumed fixed spectrum for the excess.
This test is similar in spirit to the spherical-harmonic marginalization procedure of Ref.~\cite{Buschmann:2020adf}.

\begin{figure}
\centering
\includegraphics[width=0.49\textwidth]{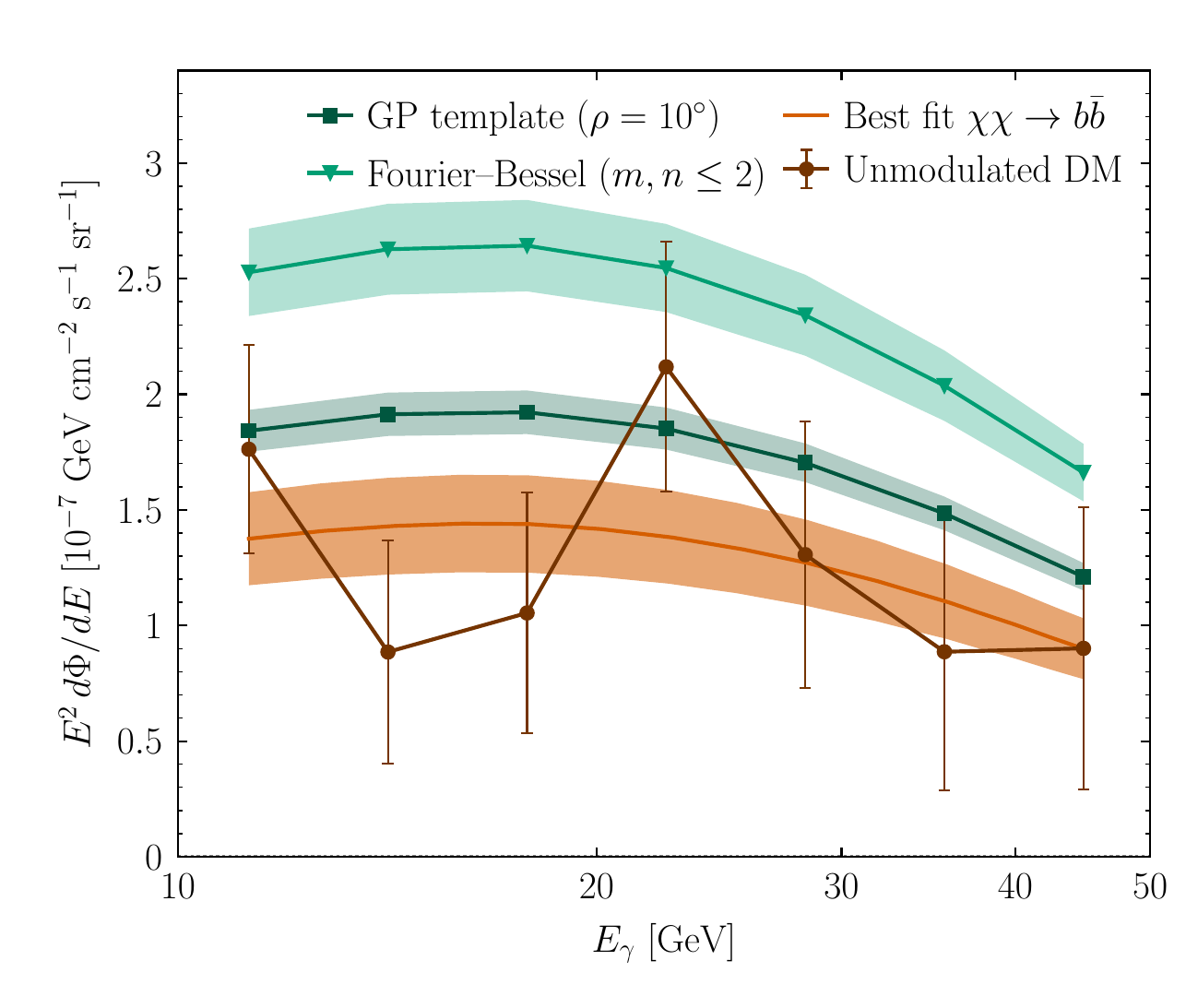}
\vspace{-0.8cm}
\caption{The spectrum of the excess under different spatial modeling choices.
For the Fourier--Bessel-modulated NFW (light green), we obtain a single spatial template by summing the best-fit mode templates. 
We then fit this single template to the data, fixing the spectral shape to that of a 400\,GeV DM particle annihilating to $b\bar{b}$ and fitting only the overall normalization.
Similarly, for the GP-modulated NFW (dark green), we fix the GP template to its best-fit shape and repeat the analysis.
For comparison, we show the bin-by-bin spectrum (brown) and the best-fit DM spectrum (orange) obtained with the standard annihilating DM template.
Model~J is used for the background model in all fits.
}
\vspace{-0.5cm}
\label{fig:dm_morph_spectra}
\end{figure}

As our spatially flexible templates, we use the Fourier--Bessel-modulated versions of the $J$-factor template introduced in Sec.~\ref{sec:templates}.
Within a given ROI, we define the modulated spatial templates as follows:
\begin{equation} \label{eq:FourierBessel}
S^{c,s}_{mn}(\hat{n}) = T(\hat{n})\,
B_m\!\left(k_{mn}\frac{r}{R}\right) \times
\begin{cases} \cos m\phi \\ \sin m\phi \end{cases}
\end{equation}
where $T$ is the spatial $J$-factor map, and $B_m$ is the Bessel function of the first kind of order $m$.
The relevant angles are defined as follows.
The angle $r$ is the angular separation from the Galactic center, such that $\cos r = \cos b \cos \ell$, and $R$ is the angular radius of the smallest circle about the Galactic center enclosing the ROI.
The angle $\phi$ is the angle about the Galactic center, measured from $+\ell$ towards the north Galactic pole, so that $\tan\phi = \tan b / \sin \ell$.
The $c$ and $s$ superscripts correspond to the cosine and sine Fourier modes, respectively.
The values $k_{mn}$ are set by Neumann radial boundary conditions, $\partial_r B_{m}(k_{mn}r/R)|_{r=R} = 0$, {\it i.e.} $k_{mn}$ is the $n^\mathrm{th}$ positive zero of $B_m'$.
We choose Neumann instead of Dirichlet boundary conditions for our Bessel functions so that the summed modulation is not forced to vanish at $r=R$.
For $m=0$ we also include the constant mode, labeled $(0,0)$, with $k_{00}=0$; this is the unmodulated $J$-factor template.

To avoid simply introducing a large number of degrees of freedom when using these templates, we implement a joint spatial-spectral analysis as described in Sec.~\ref{sec:likelihoods} instead of performing the standard bin-by-bin spatial analysis.
To reiterate, for the modulated template, we fix the relative normalization across energy bins to a predetermined spectrum, such as that for a specific DM annihilation signal.
As a representative DM model for the Totani25 excess, we consider DM annihilation to $b\bar{b}$ for DM with a mass of 400\,GeV; this DM mass provides the best fit to the DM spectrum extracted from the Model~J analysis.
For comparison, we also repeat the exercise in the Galactic center; there we take as characteristic for the GCE the spectrum of a DM particle with a mass of 50\,GeV annihilating to $b\bar{b}$.

The results of these analyses, including 11 modes up to $(m,n)\leq(2,2)$, are shown in Fig.~\ref{fig:morph_map}.
The top row shows results for the Galactic center ROI, over an energy range of 1--50\,GeV, while the bottom row shows results from the Totani25 ROI, over an energy range of 10--50\,GeV.
In the central braces, we show the intensity maps $I_{\gamma,mn}$ for the five mode templates that contribute most prominently.
These are assessed as those with the largest spatially integrated absolute-value intensities, {\it i.e.} $\int_{\rm ROI}d\Omega\, |I_{\gamma,mn}|$.
In the right panels, we show the intensity summed over all 11 modes.
Both the central templates and the right-hand panels in each row share the same intensity color scale, indicated at the far right.

Allowing for 11 Fourier--Bessel modes tied spectrally across bins instead of only the unmodulated $J$-factor template, with the DM spectrum fixed to the same DM model so that the models are nested, improves the fit by $2\Delta \ln \mathcal{L} = 136$ for the analysis in the Totani25 ROI.
Formally, assuming Wilks' theorem, this corresponds to a $10.2\sigma$ improvement to the fit, given the 10 additional degrees of freedom.
Moreover, there is strong evidence for a quadrupole component.
Increasing from the $m \leq 1$ modes (7 modes total) to the $m \leq 2$ modes (11 total) results in $2\Delta \ln \mathcal{L} = 62$, which is a $7.1\sigma$ improvement for 4 additional degrees of freedom.
This should be contrasted with the case of the GCE, as studied in the Galactic center ROI.
For the analogous analysis, $2\Delta \ln \mathcal{L} = 111$ when going from the unmodulated template to $m \leq 2$, which is also significant ($9.0\sigma$), but most of that improvement is in the dipole ($2\Delta \ln \mathcal{L} = 81$ from adding the $m = 1$ modes), which is consistent with a previously identified north-south asymmetry for the GCE in Refs.~\cite{Leane:2020nmi,Leane:2020pfc}.
Moving beyond the dipole, we find $2\Delta \ln \mathcal{L} = 14$ going from $m \leq 1$ to $m \leq 2$, which is less than 3$\sigma$ ($2.6\sigma$) evidence for a quadrupole component for the GCE.

The decomposition reveals that the Galactic center is dominated by the first few modes, producing a structure that remains nearly rotationally symmetric, albeit with a visible north-south asymmetry.
By contrast, the Totani25 ROI includes large contributions from higher-order modes, suggesting that when given the freedom it quickly perturbs away from the prediction for DM annihilation.
In particular, the rotationally symmetric modes trade off against each other and combine with the $m>0$ modes, producing a map dominated by two jet-like features, a north-south asymmetry, and regions with large oversubtraction towards the plane.
Especially notable is the bright southern feature that coincides with the southern-hemisphere cocoon~\cite{Su:2012gu,Fermi-LAT:2014sfa,Cholis:2026rba}.
These results are suggestive that the Totani25 excess corresponds to mismodeling in large-scale features of the data with hard spectra.
In App.~\ref{app:extended_morph}, we present a similar analysis, including Fourier--Bessel modes up to $(m,n)\leq 5$.
Extending to $(m,n)\leq 5$ (45 additional amplitudes) improves the fit to the Totani25 excess by a further $2\Delta\ln\mathcal{L} = 105$ (formally $4.9\sigma$), roughly 2 per added amplitude compared with $\sim$14 per amplitude up to $(m,n)\leq 2$.
The same extension applied to the GCE in the Galactic center ROI (1--50\,GeV, with the spectrum of 50\,GeV DM annihilating to $b\bar{b}$) gives a comparable $2\Delta\ln\mathcal{L} = 83$ (formally $3.5\sigma$), so the higher-order modes do not distinguish between the two excesses; the difference lies at low order, in the quadrupole.

In Fig.~\ref{fig:dm_morph_spectra} we compare the spectrum extracted with the Fourier--Bessel-modulated NFW template to that found with the unmodulated NFW template.
We find that the modulated NFW template picks up more flux than the unmodulated template.
The data points show the results of the individual energy bin template fits with the NFW template, assuming Model~J.
The orange band is the best-fit DM model ($m_\chi = 400$\,GeV) with associated statistical uncertainties on the cross section.
The Fourier--Bessel band is computed by fixing the relative normalizations of the mode templates to their best-fit values and then performing an additional analysis where only the overall flux associated with the summed templates varies.

These conclusions persist under several variations in our approach.
For example, if instead of Model~J we use the Totani25 diffuse model, similar maps emerge.
The bright southern feature is also stable under the addition of further modes, as we show in Fig.~\ref{fig:morph_large_modes}.

\subsection{Gaussian Process Modeling}
\label{sec:GP_excess}

\begin{figure*}
\centering
\includegraphics[width=0.97\textwidth]{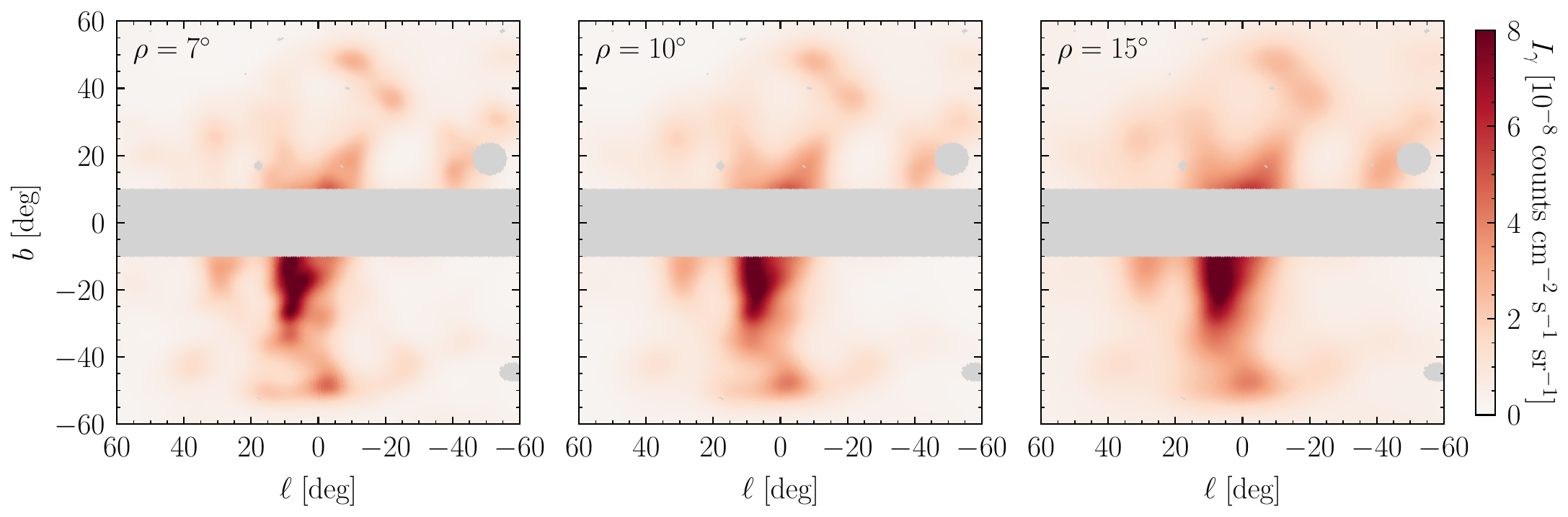}
\vspace{-0.2cm}
\caption{A GP analysis of the Totani25 excess using data from 10--50\,GeV; each panel shows the pixel-wise median intensity of the GP component.
The GP map is positive by construction (see Sec.~\ref{sec:GP_excess}), whereas the Fourier--Bessel map of Fig.~\ref{fig:morph_map} may take negative values.
The GP is fixed to have the spectrum of 400\,GeV DM annihilating to $b\bar{b}$ to allow the method to recover a morphology motivated by DM annihilation.
The prior mean of the GP log-rate follows the NFW $J$-factor template: with zero GP fluctuations, the map would be proportional to the NFW template.
Instead, what the GP recovers most prominently is the southern cocoon.
Results are shown for three values of the correlation scale, $\rho$, increasing from left to right.
Fixing a particular correlation scale does not influence the visual appearance of the excess picked out by the GP.}
\vspace{-0.5cm}
\label{fig:gp_dm_spec}
\end{figure*}

Section~\ref{sec:FB} provides the results of one approach to adding freedom to the NFW template.
Here we present a second by using a GP model for the excess.
As in the Fourier--Bessel analysis of the previous subsection, we start from the NFW $J$-factor template and allow it to be modulated; the main difference is that the excess is described by the NFW template multiplied by a positive spatial modulation characterized through the GP model.
To implement this, we closely follow the application of the GP method to the GCE in Ref.~\cite{Ramirez:2024oiw} (see also Refs.~\cite{Mishra-Sharma:2020kjb,Mishra-Sharma:2021oxe}).
The GP describes the log-rate in each pixel as the logarithm of the NFW $J$-factor template plus a constant, $m_0$, and spatially correlated deviations that are assigned a zero-mean GP prior and inferred from the data; the exponential of the log-rate gives the spatial template, which is positive by construction.
With no deviations, the template is the NFW template, with a normalization set by $m_0$; the deviations rescale it multiplicatively.
The covariance of the deviations between pixels, and hence the smoothness of the map, is set by a Mat\'ern-3/2 kernel with correlation scale $\rho$ and with amplitude fixed to 1.
We consider $\rho = 7^\circ$, $10^\circ$, and $15^\circ$, motivated by Ref.~\cite{Ramirez:2024oiw}, where the correlation scale was fit and around $10^\circ$ yielded the best performance.
The GP and the background template normalizations are fit jointly using variational inference, and the maps we show are the pixel-wise medians over samples from the resulting approximate posterior.
We perform this analysis in the default Totani25 ROI.
Full details are given in App.~\ref{app:GP}.

We fix the GP morphology to be the same in every energy bin and enforce that the spectrum follows that of 400\,GeV DM annihilating to $b\bar{b}$ (see Sec.~\ref{sec:likelihoods}).
We allow the cross section (overall normalization of the spectrum) to float as a free parameter through floating $m_0$.
We use only energies from 10--50\,GeV.
No separate NFW template is included in this fit.
Taking the prior mean of the log-rate to follow the NFW template ensures that the prior does not disfavor a DM-like morphology.

The resulting maps are shown in Fig.~\ref{fig:gp_dm_spec}; the recovered morphology is similar for all three correlation scales.
What the analysis picks out most prominently is the southern cocoon, overlapping the bright southern feature in Fig.~\ref{fig:morph_map}.
Once again, we conclude that this is a prominent feature of the high-latitude and high-energy data.
What the GP does not recover, however, is anything that looks like a DM annihilation template, even though the prior mean of its log-rate follows the NFW template.
This remains true even if we include in our background templates the model for the cocoons from \CholisCocoon{} and reapply the GP analysis: the GP map remains concentrated around the southern cocoon, suggesting it has not been modeled perfectly, and broadly looks similar to the maps in Fig.~\ref{fig:gp_dm_spec}.\footnote{Note that we also test using the GP without any spectral information, analyzing only a single bin formed by summing the 10--50\,GeV data; the resulting morphology is close to identical.}

In Fig.~\ref{fig:dm_morph_spectra} we compare the best-fit spectrum from the GP analysis with those found from the pure NFW and the Fourier--Bessel-modulated NFW analyses.
The flux picked up using the GP approach in the Totani25 ROI is comparable to, though slightly larger than, that found from the pure NFW analysis, which suggests that the full Totani25 excess is well explained by emission that does not trace that expected from DM annihilation.
Note that as for the Fourier--Bessel case, we compute the error band on the GP spectrum by fixing the GP template to its best-fit shape and then performing an additional template analysis where only the overall flux of that template is allowed to vary.

\section{Interplay of the Totani25 excess and the Fermi Bubbles}
\label{sec:Bubble_Interplay}

As shown so far, the Totani25 excess is a real feature of the Fermi data, although its spatial morphology appears challenging to reconcile with what we would expect from DM.
In particular, it appears elongated perpendicular to the plane and correlated with the Fermi bubbles.
In the previous section, we saw that when the excess is provided more freedom to adjust its morphology, it picks out features that could be associated with the Fermi bubbles such as the cocoons (see Figs.~\ref{fig:morph_map} and~\ref{fig:gp_dm_spec}).

\begin{figure}
\centering
\includegraphics[width=0.48\textwidth]{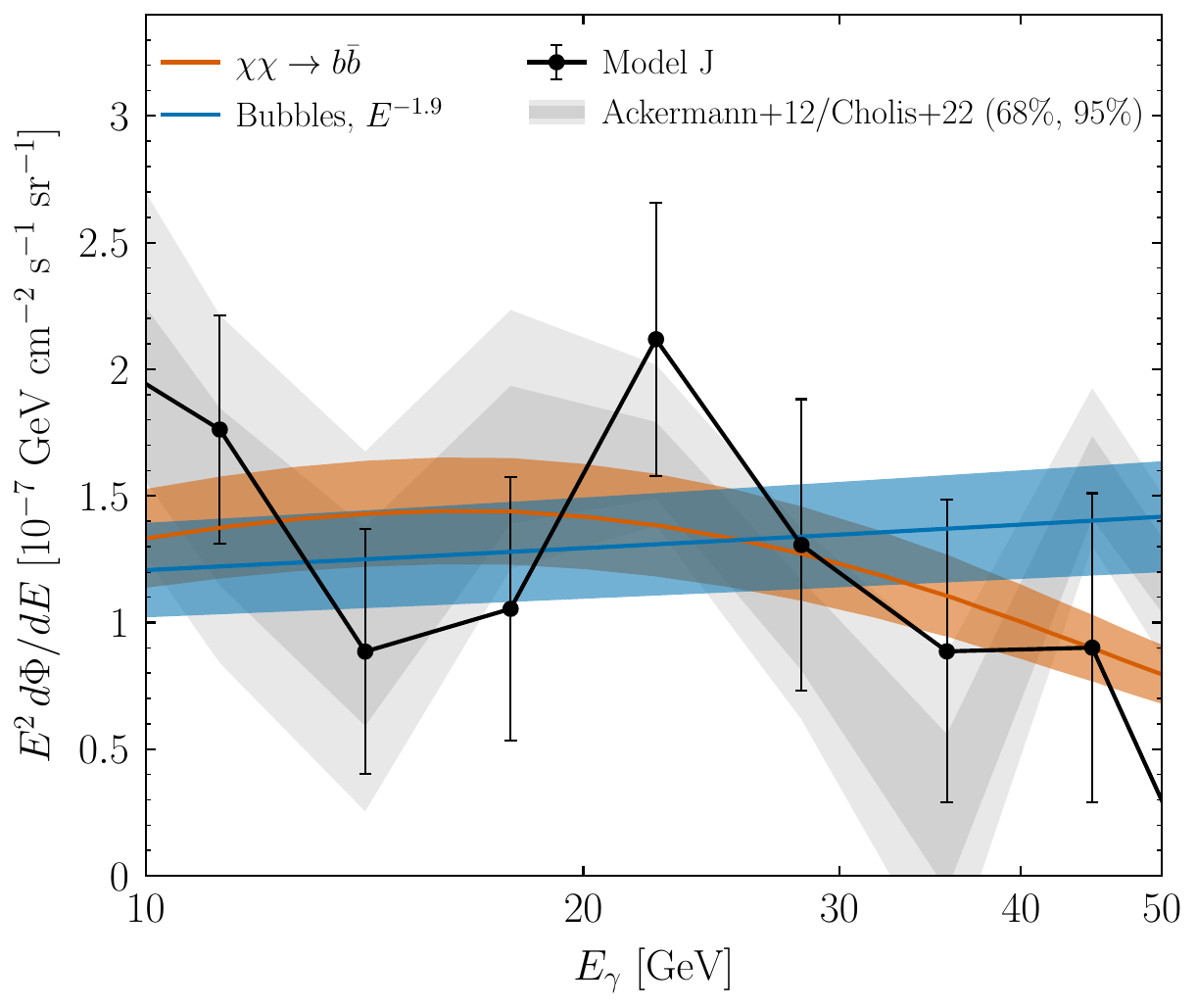}
\vspace{-0.8cm}
\caption{A comparison of the Totani25 excess best-fit DM annihilation spectrum ($m_{\chi}=400$ GeV, orange) to the Fermi bubbles (blue) in the 10--50\,GeV energy range where the excess peaks.
The spectrum for the excess extracted for Model~J is shown in black, whereas the envelope of results from the 208 models of \AckermannDiffuse{} and \CholisDiffuse{} is shown in gray; cf.~Fig.~\ref{fig:diffuse_specs}.
The data does not sharply distinguish between the DM and bubbles spectra.
}
\vspace{-0.5cm}
\label{fig:dm_bub_spectra}
\end{figure}

Here we explore the interplay between the Totani25 excess and Fermi bubbles in more detail.
Superficially, both emission components are large-scale features of the Fermi data that appear at high latitudes and have a relatively hard spectrum.
The spectral similarity is highlighted in Fig.~\ref{fig:dm_bub_spectra}: over 10--50\,GeV, where the excess is most prominent, the data does not sharply separate the spectrum of the bubbles ($\sim$$E^{-1.9}$~\cite{Fermi-LAT:2014sfa}) from heavier mass DM undergoing hadronic annihilations.
(The DM spectrum is set to the best-fit mass and cross section, whereas for the bubbles we show the best fit of the power-law spectrum to the same Model~J result.)
Given the spectral degeneracy, in this section we study whether spatial information can separate the components.
More to the point, although the existence of the bubbles is robustly established~\cite{Dobler:2009xz,Su:2010qj,Fermi-LAT:2014sfa}, given we do not fully understand their nature, it remains possible that their spatial morphology is not flat.
If so, an appropriate modification to the Fermi bubbles could largely absorb the Totani25 excess.
Here we entertain that question carefully.

We take two approaches to the problem.
First, we study whether modifications of the bubbles can remove a preference for the excess, and in particular investigate the claim of \CholisCocoon{} in this direction.
Second, in the spirit of Fig.~\ref{fig:morph_map}, we consider how the shape of the bubbles varies away from a flat morphology if they are given additional freedom to adjust, and by how much this reduces the excess.
In App.~\ref{app:cocoon}, we explore a related question of the interplay between the southern cocoon and the north-south asymmetry of Sec.~\ref{sec:NS}, finding the cocoon appears to be a key driver of the asymmetry.
We conclude that although the Totani25 excess can vary significantly as a function of how we model the bubbles, no choice completely removes a preference for it in the data over the full Totani25 ROI.

\subsection{Is the Excess a Feature of the Bubbles?}

\begin{figure}
\centering
\includegraphics[width=0.49\textwidth]{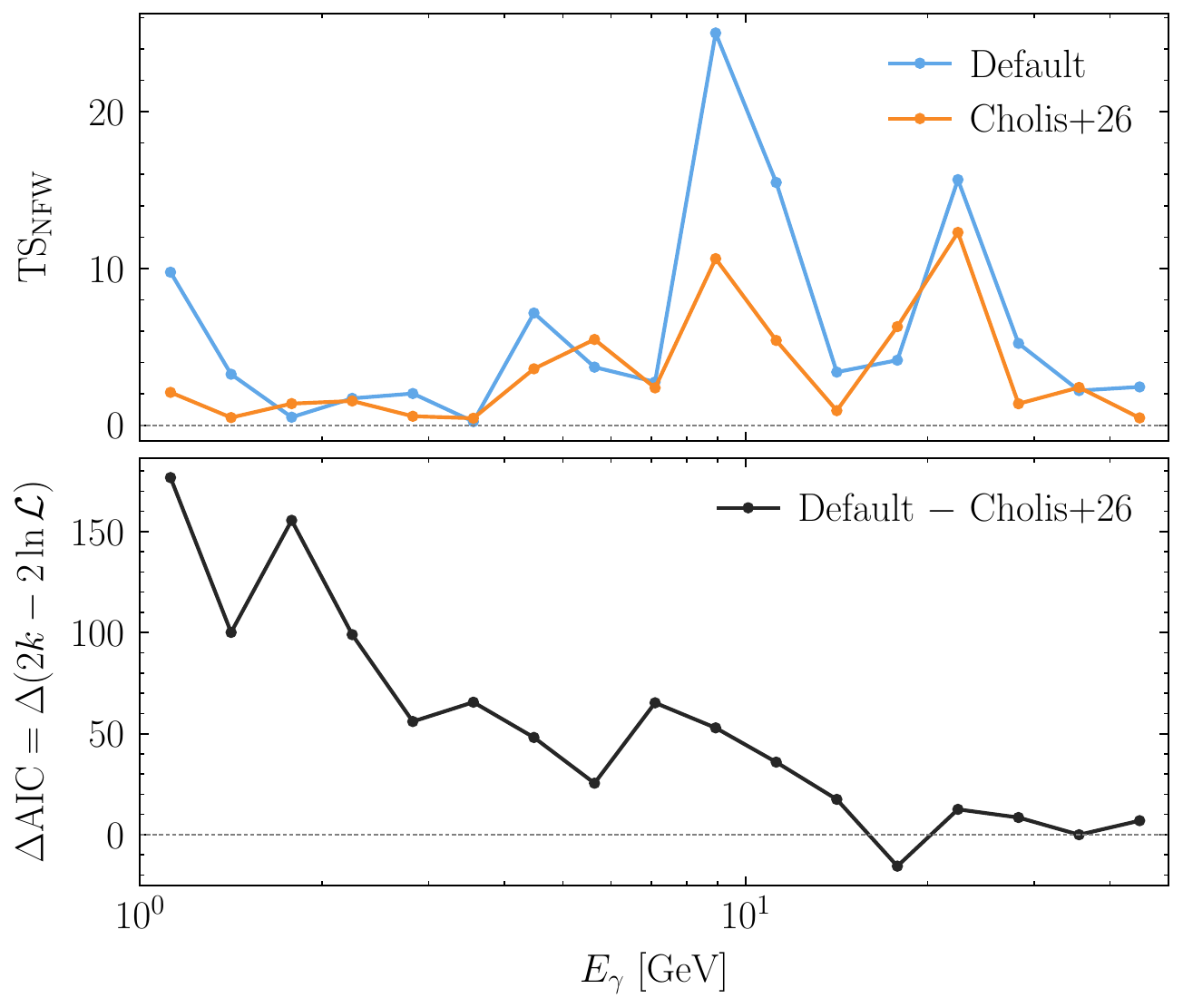}
\vspace{-0.7cm}
\caption{(Top) The TS in favor of an NFW $J$-factor template as a function of energy; the TS is defined as the difference in $2 \ln \mathcal{L}$ between a fit with and without the NFW template.
The TS is shown for our default flat-bubbles analysis and also when those are replaced by the new bubbles model of \CholisCocoon{}.
The new bubbles lower the TS most strongly between 8 and 13\,GeV, while the TS summed over the two energy bins nearest 20\,GeV, where the Totani25 excess peaks, is nearly unchanged.
(Bottom) The difference in AIC, as used in Fig.~\ref{fig:diffuse_nlls}, between our default analysis and one using the \CholisCocoon{} bubbles (both including a DM template).
The bottom panel shows that at lower energies, the new bubbles noticeably improve the fit; between 10 and 50\,GeV the improvement is smaller, and the fit is slightly degraded in the bin centered at 17.8\,GeV.
The results use Model~J, although the findings are qualitatively identical with the Totani25 diffuse model.}
\vspace{-0.3cm}
\label{fig:nll_cholis_bubs}
\end{figure}

\begin{figure}
\centering
\includegraphics[width=0.48\textwidth]{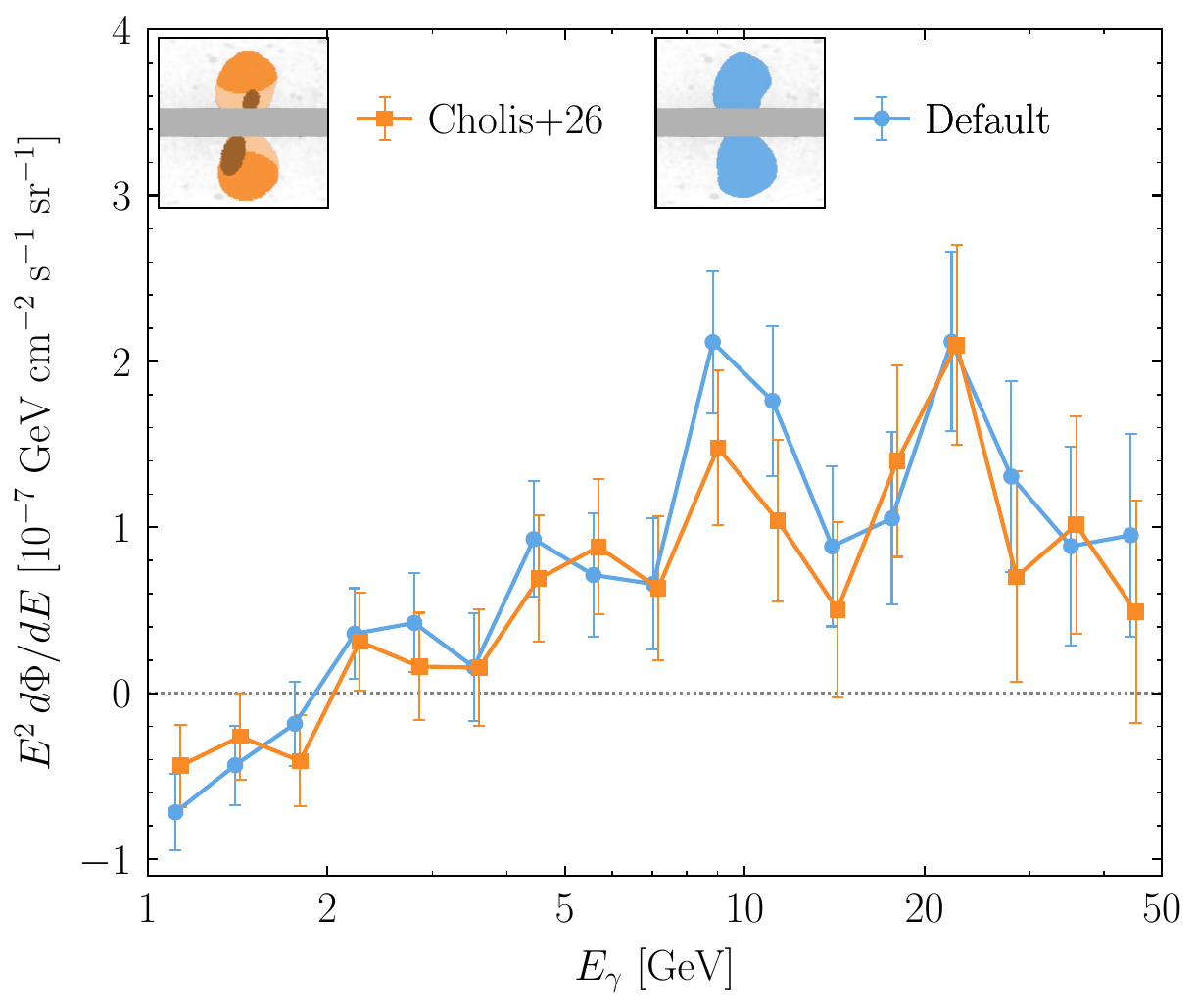}
\vspace{-0.7cm}
\caption{
Spectrum of the Totani25 excess analyzed in the Totani25 ROI ($10^\circ<|b|<60^\circ$ and $|\ell|<60^\circ$) with our default bubbles template (blue) compared to the spectra obtained when using the modified bubbles and Loop~I relative normalizations introduced in \CholisCocoon{} (orange).
Results are shown using Model~J for the diffuse background.
The emission around 20\,GeV appears robust.}
\vspace{-0.5cm}
\label{fig:spectra_cholis_bubs}
\end{figure}

The results so far are suggestive that the emission may stem from a mismodeled aspect of the bubbles.
The sharpest realization of this possibility would be if a physically motivated modification to the bubbles were to fully absorb the Totani25 excess.
\CholisCocoon{} recently argued for exactly this, and produced a new model for the bubbles that was claimed to account for the emission; we study this claim here.

\CholisCocoon{} considered three modifications of the flat Fermi bubbles template from Ref.~\cite{Su:2010qj}.
First, the boundaries of the bubbles were revisited, with five variations tested to see which gave the best fit within the Totani25 ROI.
The modification most favored by the data was ``Edges Alternative E,'' and so we study this variation in what follows.
Second, a physical model for the cocoon features identified in the bubbles was constructed.
As already mentioned, the cocoons had been identified in earlier studies~\cite{Su:2012gu,Fermi-LAT:2014sfa}, with \CholisCocoon{} building on these with the cocoons modeled with the explicit 3D geometry of two coaxial, tilted, prolate ellipsoids of uniform emissivity.
Third, an inner bubbles template was constructed that corresponds to a pair of oblate spheroids centered above and below the plane with equal north and south emissivity.
\CholisCocoon{} find that replacing the NFW template with the inner bubbles gives a much better fit to the data, and conclude that the need for a DM-like component of the magnitude claimed in \Totani{} then vanishes, although a much dimmer DM signal may exist.
With the modified edges and the cocoons alone, they find that the NFW template still improves the fit, with its flux at 20\,GeV reduced by at least a factor of two.
They do not report a fit in which the NFW template is included together with all three new components.

We test these claims by incorporating the bubbles templates presented in \CholisCocoon{} into our own template fits.\footnote{In performing this comparison we note that our dataset and modeling choices are not perfectly aligned with \CholisCocoon{}.
For example, we use an extra year of Fermi data, slightly modified quality cuts, a different point-source masking prescription, and we use \texttt{HEALPix} rather than Cartesian binning.
Additionally, \CholisCocoon{} use \texttt{CLEAN} front-converting events in 16 energy bins, with 20\,GeV falling in a bin spanning 10.8--23.7\,GeV; we use \texttt{ULTRACLEANVETO} PSF3 events in narrower bins (see Sec.~\ref{sec:data_selection}).
They include $\chi^2$ penalty terms on the normalizations of the bubbles, isotropic, and Loop~I templates, whereas our template normalizations float freely in each energy bin (see Sec.~\ref{sec:likelihoods}).}
Since the bubbles model of \CholisCocoon{} replaces our single flat bubbles template with several new templates, the two fits are not nested and have different numbers of free parameters, so they cannot be compared with a likelihood-ratio test.
We instead compare them using the AIC, given in Eq.~\eqref{eq:AIC} as ${\rm AIC} = 2k - 2\ln \mathcal{L}$.
As our fits are independent in each energy bin, we evaluate the AIC bin by bin; the difference in $k$ between the two fits is then the same in every bin, so the change in AIC differs from the change in $2\ln\mathcal{L}$ only by a constant.
Note that $k$ counts only the parameters floated in our fit, and not {\it e.g.} the degrees of freedom associated with the selection among alternative bubbles edges in \CholisCocoon{}.
(This is the same criterion we use to compare diffuse models in App.~\ref{app:diffuse_gof}.)

In Fig.~\ref{fig:nll_cholis_bubs} we study the improvement in the quality of fit as a function of energy when using the alternative bubbles templates.
The new templates provide a clear improvement in the fit overall, especially at lower energies.
Further, they lower the TS in favor of the NFW template in most of our energy bins, most strongly in the two bins between 8 and 13\,GeV, though in the two bins nearest 20\,GeV the summed TS is nearly unchanged.
In Fig.~\ref{fig:spectra_cholis_bubs} we show the spectrum inferred for the excess, using Model~J, both with and without the \CholisCocoon{} bubbles templates: above 10\,GeV the spectrum we extract for the emission is largely unaltered by which bubbles template is used.
As noted in Sec.~\ref{sec:NS}, however, with these templates the flux extracted from a fit to northern hemisphere data alone is driven towards zero or negative.
In App.~\ref{app:cocoon}, we show that if we add just the cocoon template from \CholisCocoon{}, then the inferred DM flux in the southern hemisphere is decreased, although emission associated with the excess remains (see Fig.~\ref{fig:cocoon_NS}).
We conclude that the modified bubbles treatment reduces (at some energies) but does not remove a preference for the Totani25 excess when the NFW template is fit together with all three new components; our finding is consistent with the recent analysis in Ref.~\cite{Abazajian:2026zgg}.

\begin{figure*}
\centering
\includegraphics[width=0.98\textwidth]
{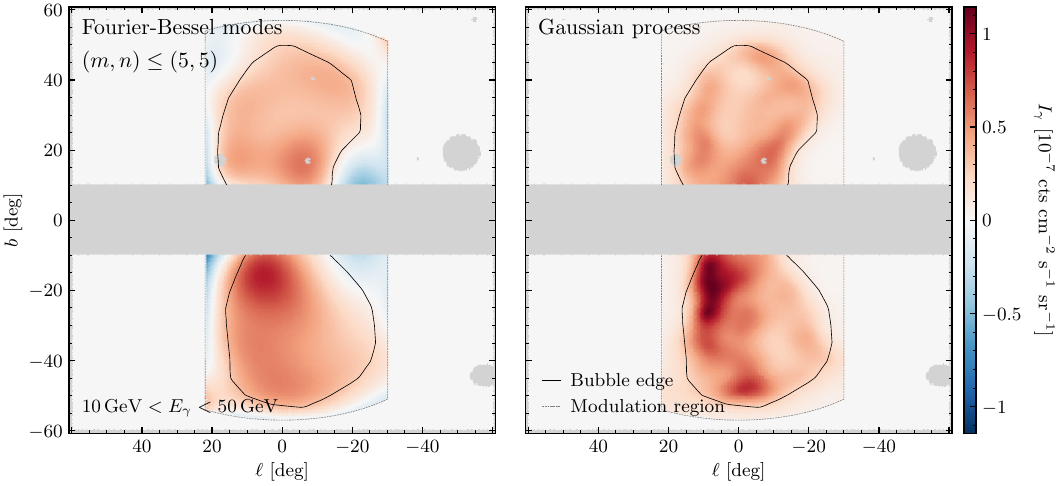}
\vspace{-0.2cm}
\caption{The modified Fermi bubbles morphology extracted from a Fourier--Bessel mode decomposition (left) and GP (right).
Both start from a spatially uniform template within the region $-30^\circ < \ell < 22^\circ$ and $r < 57^\circ$, labeled the modulation region.
We show also the edges of the flat bubbles template; these are drawn to show the models roughly recover the bubbles and play no role in the analysis.
In both cases, a fit from 10--50\,GeV is performed with all templates given an independent amplitude in each energy bin, except the bubbles which are spectrally tied to an $E^{-1.9}$ power law.
For the Fourier--Bessel analysis we include 56 modes in total, all those with $m,n \leq 5$.
In both cases the fit is performed with Model~J and without a DM annihilation template.
The southern cocoon appears prominently in both maps and the northern hemisphere bubble contains a rim with emission brighter towards the edges than the center of the feature.
Although the two methods are extremely different in their implementation, the recovered bubbles morphology is strikingly consistent.}
\vspace{-0.5cm}
\label{fig:bubbles_modulation}
\end{figure*}

\subsection{Modulating the Bubbles Morphology}

An alternative strategy we can pursue to isolate what bubbles modifications are preferred by the data is to infer the morphology of the bubbles, as we did for the NFW $J$-factor template in Figs.~\ref{fig:morph_map} and \ref{fig:gp_dm_spec}.
In particular, here we explore what happens when we apply the Fourier--Bessel modulation and GP to a region surrounding the bubbles to infer their morphology.
In both cases, we start from a spatially constant prior mean over a region surrounding the bubbles,  $-30^\circ < \ell < 22^\circ$ and $r < 57^\circ$.
The modulated bubbles templates are fixed to have a spectrum of $E^{-1.9}$, which is the measured spectrum of the bubbles~\cite{Fermi-LAT:2014sfa}.
We perform the fits across the full Totani25 ROI and over an energy range 10--50\,GeV.

First, we omit the NFW template to study the background-only hypothesis.
Applying the Fourier--Bessel and GP methods in this case, we obtain the bubbles morphologies shown in Fig.~\ref{fig:bubbles_modulation}.
The results include Fourier--Bessel modes up to $m,n\leq 5$, and we use $\rho = 10^\circ$ for the GP.
There is a great similarity between the recovered bubbles templates; the southern cocoon is identified as the brightest feature in both.
A brightening of the emission towards the rim of the bubbles in the northern hemisphere is also apparent in both recovered maps.
We note that an increasing concentration of the bubbles flux towards the rim at higher energies was predicted in Ref.~\cite{Mertsch:2011es} for a model of relativistic electrons accelerated by plasma wave turbulence and also in Ref.~\cite{Fujita:2013jda}, where the bubbles are modeled as scaled-up supernova remnants.

Although the morphology of the Fermi bubbles may offer clues to their origin, the upper boundary and positive-longitude edge ($\ell\sim20^\circ$) of the northern bubble overlap substantially with Loop~I.
Loop~I does, however, have a different spectral index than the bubbles (it is closer to $\sim$$E^{-2.4}$~\cite{Fermi-LAT:2014sfa}), so the spectral tying implemented should somewhat break the degeneracy between the two.

\begin{figure}
\centering
\includegraphics[width=0.48\textwidth]{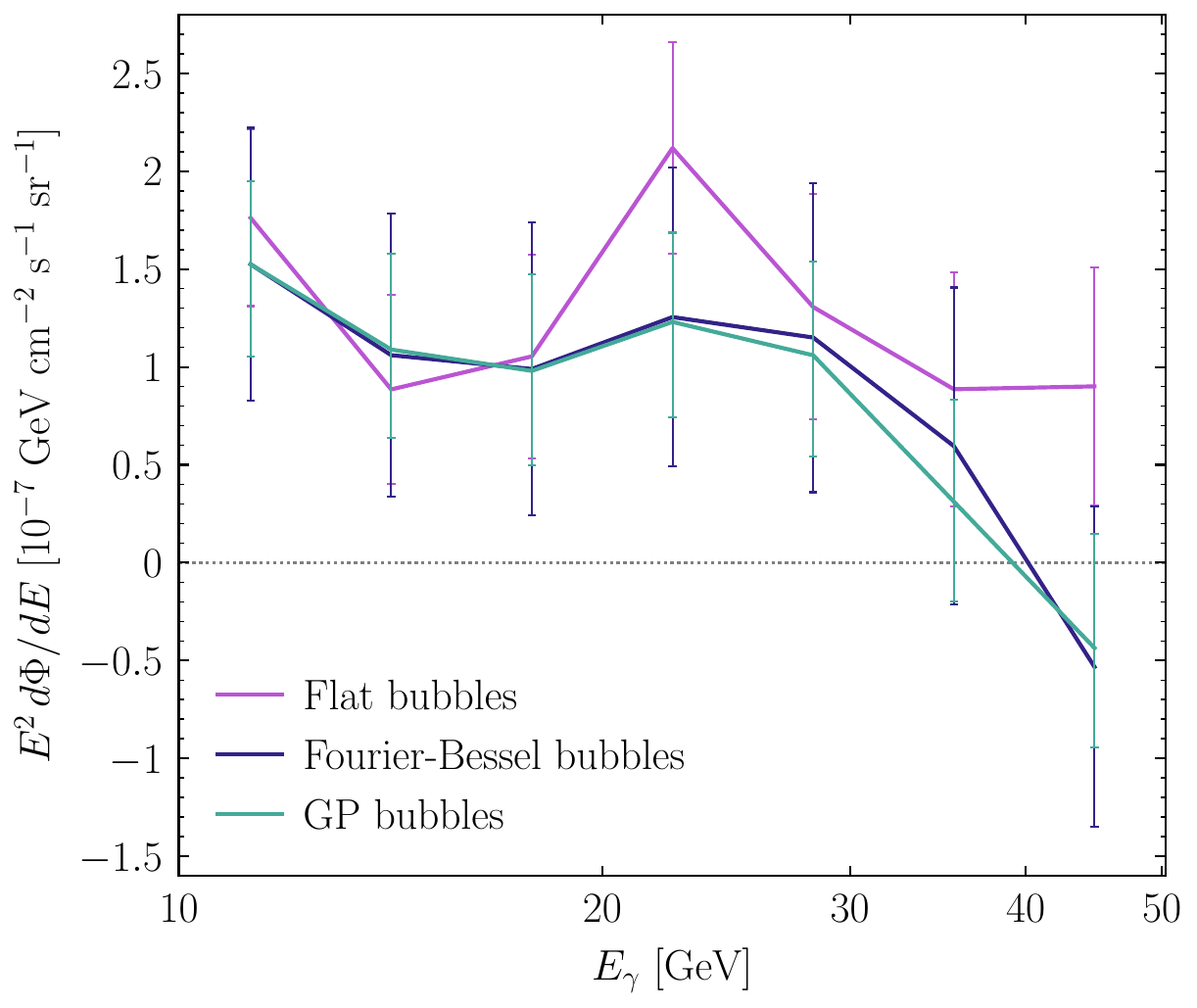}
\vspace{-0.7cm}
\caption{Impact on the DM spectrum of the Totani25 excess from modifying our model for the Fermi bubbles.
The spectra are extracted while simultaneously fitting the modulated bubbles templates (Fourier--Bessel modulations in purple, GP in green) and compared to our fiducial flat bubbles results (pink).
The remaining templates are treated as for our fiducial Model~J analysis (see text for details).
We see strong agreement between the Fourier--Bessel technique and the GP, and both are relatively consistent with our fiducial result, though the modulated bubbles analyses return slightly lower DM normalizations.}
\vspace{-0.5cm}
\label{fig:totani_spectra_modbub}
\end{figure}

Next, we turn towards studying how the additional modeling freedom of the bubbles affects the Totani25 excess.
For these analyses, we restore the DM annihilation template while simultaneously fitting either the Fourier--Bessel modulations or the GP to account for the bubbles.
The resulting DM annihilation fluxes are shown in Fig.~\ref{fig:totani_spectra_modbub}: the spectrum of the excess is reduced around 20\,GeV, but otherwise is largely unchanged from our fiducial analysis when giving the bubbles additional morphological freedom.
These tests suggest again that although there is an interplay between the Totani25 excess and the bubbles, allowing the bubbles additional morphological freedom does not account for the excess.
Furthermore, in App.~\ref{app:extended_morph} we show explicitly that the excess appears outside the bubbles region; see, in particular, Fig.~\ref{fig:jet_spectra}.

As a final comment, it is interesting to consider whether the southern cocoon, the brightest feature in both recovered bubbles maps, could drive part of the north-south asymmetry of Sec.~\ref{sec:NS} (see App.~\ref{app:cocoon}).
We find that adding a cocoon template reduces the asymmetry: with a template cut from our GP map of the excess, which is extracted from the excess itself, the fluxes in the two hemispheres become consistent between 10 and 50\,GeV, while with the independent cocoon template of \CholisCocoon{} the southern flux remains above the northern flux in most bins.
Even if the southern cocoon helps explain the north-south asymmetry, the remaining excess with that removed is still not spherically symmetric as would be expected from DM annihilation.

\section{Tension between the Totani25 excess and the Galactic Center}
\label{sec:GC_consistency}

\begin{figure*}[!t]
\centering
\includegraphics[width=0.98\textwidth]{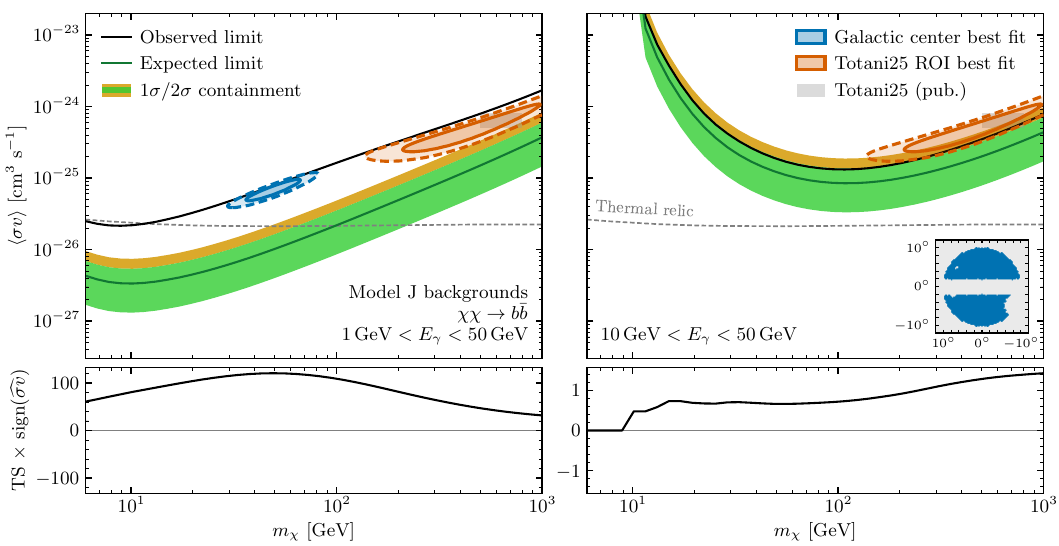}
\vspace{-0.2cm}
\caption{(Left) Constraints from the Galactic center on the DM annihilation cross section to $b\bar{b}$ as a function of the DM mass.
The analysis is performed in a circular ROI around the Galactic center ($r<10^{\circ}$) masking out the Galactic plane (keeping $|b|>2^{\circ}$).
The ROI is shown in the inset in the bottom-right corner of the right panel.
We include data between 1 and 50\,GeV, and use the Model~J background model.
The observed 95\% upper limit is shown in solid black, the expected limit is shown in dark green, and the 68\% and 95\% containment bands of the expected limit are shown in green and gold, respectively.
The best-fit region for the DM mass and annihilation cross section from this analysis is shown in blue; the 68\% containment contour is in solid blue, and the 95\% containment contour is in dashed blue.
The same are shown in orange for the Model~J analysis in the Totani25 ROI with data from 10--50\,GeV.
The gray box indicates the preferred region for the excess quoted by \Totani{}, and the gray dashed line indicates the thermal-relic cross section~\cite{Steigman:2012nb}.
The bottom panel shows the discovery test statistic multiplied by the sign of the best-fit annihilation cross section.
We find a preference for a roughly 50\,GeV DM candidate with a larger-than-thermal annihilation cross section, {\it i.e.} our analysis recovers the GCE.
This strong detection results in weak upper limits.
(Right) An identical analysis, but limiting the data to energies between 10 and 50\,GeV.
The low-energy peak of the GCE is removed, resulting in stronger upper limits at large DM masses.
A small excess remains, yielding upper limits from the Galactic center in mild tension with preferred parameter space from the Totani25 ROI analysis.
}
\vspace{-0.5cm}
\label{fig:gc_limits}
\end{figure*}

The Totani25 excess appears to be a robust feature of the data, though as we show in the prior sections its spatial morphology suggests it might be related to the bubbles and, in particular, does not have the spherical symmetry expected from DM annihilation.
Still, in this section we further entertain the possibility that it arises from DM annihilation.
In that case, we would generically expect the signal to brighten as we move towards the Galactic center; recall, the Totani25 ROI masks the region $|b|<10^{\circ}$.
Therefore, here we present the results of spatial analyses searching for halo-like emission in a region closer to the Galactic center.

A fundamental challenge in performing the comparison is that there is already an excess in the inner Galaxy: the GCE.
However, if we choose a photon-energy selection that removes the canonical GCE, we find that the preferred DM parameters for the Totani25 excess are in mild tension with constraints on DM annihilation in the Galactic center.
Given the improved spatial fit relative to the other diffuse models considered in this work, we set constraints using Model~J.
We consider this to be a conservative choice of diffuse modeling---the modeling freedom of Model~J sacrifices sensitivity relative to spatial fits with other diffuse models, but is less susceptible to systematic diffuse mismodeling; cf.~Fig.~\ref{fig:diffuse_nlls}.

In the left panel of Fig.~\ref{fig:gc_limits}, we show the constraints on DM annihilation (upper panel) and discovery TS times the sign of the best-fit annihilation cross section (lower panel) in an ROI around the Galactic center with $r<10^{\circ}$ and $|b|>2^{\circ}$, considering photon energies from 1--50\,GeV and using our canonical point-source mask.
The solid black line indicates the observed 95\% upper limit, while the dark green line and green (gold) bands show the expected upper limit and 68\% (95\%) containment band.
The blue contours indicate the 68\% (solid) and 95\% (dashed) containment of the best-fit annihilation cross section and mass parameters; this analysis recovers the GCE with a best-fit DM mass of $\sim$50\,GeV and a larger-than-thermal cross section, $\sigmav = (6.8\pm0.6)\times10^{-26}\,{\rm cm}^3\,{\rm s}^{-1}$, at the best-fit mass.
This fit is performed using the NFW profile of Eq.~\eqref{eq:NFW}; a steeper inner profile, $\rho_\chi \propto r^{-1.2}$ for $r \ll r_s$, results in a smaller best-fit annihilation cross section of $(2.3\pm0.2)\times10^{-26}\,{\rm cm}^3\,{\rm s}^{-1}$ at the same best-fit mass.
In orange, we show the preferred regions from the fit in the Totani25 ROI and photon energies between 10 and 50\,GeV---that analysis prefers an annihilation cross section of $(4.1\pm0.6)\times10^{-25}\,{\rm cm}^3\,{\rm s}^{-1}$ at a best-fit DM mass of $\sim$$400\,{\rm GeV}$.
We report the cross section interval at this single mass as a benchmark for quantifying tension with the Galactic center, but note that the 68\% containment interval of the DM mass from the Totani25 ROI analysis, profiling out $\sigmav$ at each mass, ranges from 260 to 670\,GeV.
The gray dashed line indicates the thermal cross section as computed in Ref.~\cite{Steigman:2012nb}.
The gray box (appearing largely behind the orange contour) indicates the DM annihilation cross section and mass range quoted as fitting the Totani25 excess in \Totani{}.
The GCE detection leads to 95\% upper limits above the Totani25 excess best-fit contour at higher DM masses.

The right panel of Fig.~\ref{fig:gc_limits} shows the same analysis limited to photon energies of 10--50\,GeV.
Removing the lower-energy bins hides the peak of the GCE, leading to upper limits in mild tension with the excess in the Totani25 ROI.
This tension is at the 2.5$\sigma$ level at $m_{\chi}=400\,{\rm GeV}$, accounting for uncertainties from the analysis in both ROIs.
The discovery TS shows a small preference for a nonzero halo-like component corresponding to annihilating DM with $m_{\chi}>500\,{\rm GeV}$.
We note that including the Galactic disk (adding back data within $|b|<2^{\circ}$ while still requiring $r<10^{\circ}$) in the Galactic center ROI leads to stronger constraints and a tension at the $4.5\sigma$ level at $m_{\chi}=400\,{\rm GeV}$; however, given the risk of Galactic disk mismodeling, we present the plane-masked results as our fiducial conservative result.

Various background modeling choices could increase the tension between the Galactic center emission and the Totani25 excess.
One possibility is the inclusion of Galactic bulge templates as in Refs.~\cite{Macias:2016nev,Bartels:2017vsx,Abazajian:2020tww,Pohl:2022nnd,Manconi:2024tgh,Song:2024iup}.
In these works, Galactic bulge templates can absorb some or all of the GCE, leading to stronger constraints on annihilating DM.
Separately, Ref.~\cite{DiMauro:2026fnp} uses a modified point-source modeling procedure that decreases the extracted flux in the high-energy tail of the GCE.
This would reduce the observed excess in the right panel of Fig.~\ref{fig:gc_limits} and lead to stronger constraints.

Finally, we note that the tension between the Totani25 ROI and the Galactic center can be reduced if the DM profile is cored.
We test this by repeating the GCE and Totani25 ROI analyses with Model~J for 10 cored DM annihilation profiles, varying the core radius from 0.1 to 1.47\,kpc.
At the upper edge of this range, the line of sight is tangent to the core sphere at an angle of $\arcsin(1.47\,{\rm kpc}/8\,{\rm kpc})\simeq 10.6^{\circ}$ from the Galactic center; this core has a negligible impact on the DM annihilation template in the Totani25 ROI.
The Totani25 ROI best-fit DM parameters therefore do not change for any core radius tested.
We find that core radii of 0.7--1\,kpc reduce the tension between ROIs at the best-fit Totani25 ROI DM mass to the 1.2--1.6$\sigma$ level.
At $r_{\rm core}=1.47$\,kpc, the Galactic center prefers a larger DM annihilation cross section than the Totani25 ROI by a factor of $\sim$1.7, removing any tension.

\section{Conclusion}
\label{sec:conclusions}

That new large-scale signals could emerge from the Fermi-LAT dataset almost two decades after the satellite's launch is remarkable.
The power and promise of Fermi has always been that it could discover a GeV to TeV scale thermal DM relic, a deeply motivated parameter space for weakly interacting massive particles.
As such, Totani's claim to have uncovered evidence for a signature potentially consistent with DM annihilation warrants careful scrutiny, even if the signal points towards a larger-than-thermal cross section and is in tension with constraints from dwarf galaxies~\cite{Fermi-LAT:2016uux,McDaniel:2023bju,Circiello:2026inp} and mildly with galaxy groups~\cite{Lisanti:2017qlb,Lisanti:2017qoz}.

Yet the Totani25 excess is not the story of a subtle signature emerging from background fluctuations only after Fermi collected sufficient data.
Across 213 diffuse models, the excess is a statistically significant feature of the data (see Fig.~\ref{fig:diffuse_nlls}).
The nature of the Totani25 excess instead turns on systematics.
Higher latitudes may avoid the complexities of the Galactic center, but they require confronting the unknown nature of the Fermi bubbles and the uncertain morphology of the large-scale emission from IC and Loop~I.

Our central conclusion is that the spatial morphology of the Totani25 excess does not appear to be consistent with that expected from DM annihilation.
Already from Fig.~\ref{fig:morph_map} it is clear that when given the freedom to do so, the excess morphs away from the expected NFW $J$-factor distribution, instead moving towards structures such as the southern cocoon and Fermi bubbles.
Our results confirm repeatedly both that the Totani25 excess appears as a large-scale feature of the high-latitude sky and that it will tend to deviate from the DM prediction whenever allowed to do so.
Further, as demonstrated in Fig.~\ref{fig:gc_limits}, the DM interpretation of the high-latitude excess is in mild tension, $\sim$$2.5\sigma$, with observations in the inner Galaxy.
Although a huge kpc-scale core in the DM density would relieve this tension (but not that from dwarfs or galaxy groups), this is a further deviation from how we would expect DM to first appear for Fermi.

Lastly, we emphasize that several of the methods we develop to study the Totani25 excess could have a broader application.
In particular, the Fourier--Bessel decomposition provides a method for testing the stability of spatial maps under large-scale perturbations, and our custom version of \texttt{p8r3}, dubbed Model~J, is far more appropriate for describing large-scale features in the Fermi data.
The Totani25 excess itself is a reminder of the broad use such techniques can find, as we continue to catalog the mysteries of the high-energy sky.

\begin{acknowledgments}
We thank Dan Hooper, Bea Noether, and Tracy Slatyer for helpful discussions related to this work.
The research of JWF was supported by the U.S.~Department of Energy under award DE-SC0017647.
KR and BRS are supported in part by the U.S.~Department of Energy under award DE-SC0025293.
The research of ES and NLR was supported by the Office of High Energy Physics of the U.S.~Department of Energy under contract DE-AC02-05CH11231.
ChatGPT and Claude were used throughout the production of this work.
The authors validated and retain full responsibility for all results.

This research used resources of the National Energy Research Scientific Computing Center (NERSC), a U.S.~Department of Energy Office of Science User Facility located at Lawrence Berkeley National Laboratory, operated under Contract No.~DE-AC02-05CH11231 using NERSC award HEP-ERCAP0037471.
This research used the Lawrencium computational cluster resource provided by the IT Division at the Lawrence Berkeley National Laboratory (Supported by the Director, Office of Science, Office of Basic Energy Sciences, of the U.S.~Department of Energy under Contract No.~DE-AC02-05CH11231).
\end{acknowledgments}

\appendix
\renewcommand{\theHfigure}{\thesection\arabic{figure}}
\renewcommand\thefigure{\thesection\arabic{figure}} 
\setcounter{figure}{0}
\counterwithin*{figure}{section}

\section{Goodness of Fit Across Diffuse Models}
\label{app:diffuse_gof}

\begin{figure*}[!t]
\centering
\includegraphics[width=0.98\textwidth]{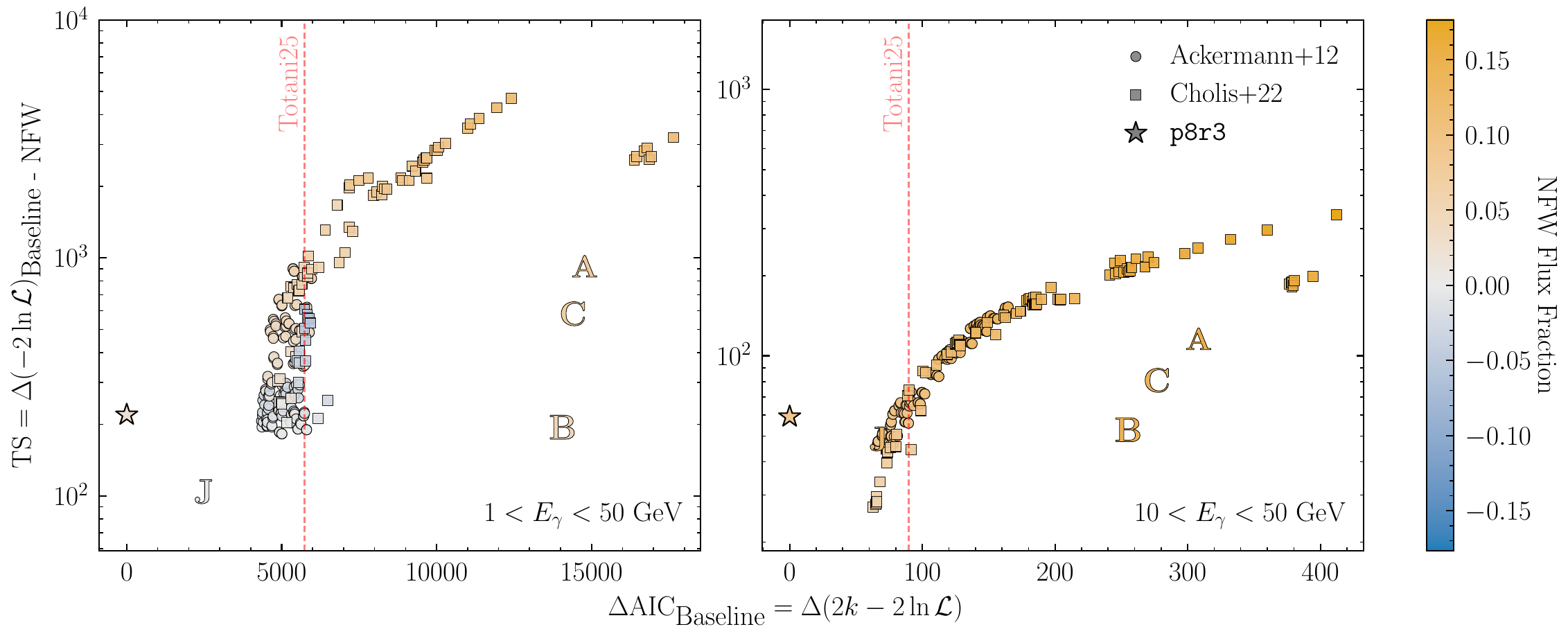}
\vspace{-0.2cm}
\caption{A comparison of the relative null-model (no DM) fit qualities in the Totani25 ROI across the diffuse models considered in this work ($x$-axis) and preferences for DM-annihilation-like excesses or deficits ($y$-axis), shown for fits over two different energy ranges, 1--50\,GeV (left) and 10--50\,GeV (right).
To account for the varying number of fit parameters between the considered diffuse models, we measure their quality of fit using the change in the AIC; see Eq.~\eqref{eq:AIC}.
The preference for the DM template is determined by a TS given by the difference in $2\ln\mathcal{L}$ between fits with and without an NFW template for each diffuse model.
Models with better null fits appear further to the left in each panel, and models with smaller DM preferences appear further towards the bottom.
The diffuse models from \AckermannDiffuse{} (\CholisDiffuse{}) are indicated by circles (squares).
The \texttt{p8r3} model, which is the best-fitting model by this measure in both energy ranges, is indicated by a star, while Models A, B, C, and J are indicated by the corresponding letters on the plot.
The AIC overstates the performance of \texttt{p8r3}, see Sec.~\ref{sec:likelihoods}.
The vertical red dashed line highlights the location of the \Totani{} diffuse model.
Each point is further colored according to whether the fit prefers a positive or negative total flux for the template; below 10\,GeV many prefer a negative value as visible in Fig.~\ref{fig:diffuse_specs}.
While there is a general negative correlation between the diffuse model quality of fit and the TS for the Totani25 excess, there is no choice of model where there is not a clear preference for the excess (or deficit).
}
\vspace{-0.5cm}
\label{fig:diffuse_nlls}
\end{figure*}

In this appendix, we compare the goodness of fit across the diffuse models considered in this work, together with the preference each shows for the Totani25 excess.
When viewed as a flux, the Totani25 excess emerges across a broad range of diffuse models (see Fig.~\ref{fig:diffuse_specs} and Sec.~\ref{sec:reproduce_excess}).
To further contextualize these results, we quantify the improvement of the fit from the addition of a DM annihilation template for each diffuse model.
We additionally decompose the results as a function of the overall quality of fit of the diffuse models; although we study a large number of diffuse models, some provide a far better fit to the observed Fermi data than others.
Both of these results are provided in Fig.~\ref{fig:diffuse_nlls}; goodness of fit is quantified by the AIC given in Eq.~\eqref{eq:AIC}.
Results are shown for two energy ranges: 1--50\,GeV (left panel) and 10--50\,GeV (right panel).
We consider both energy ranges because the higher-statistics lower-energy bins dominate results for the quality of fit; the observed counts per bin fall roughly as $E^{-2}$.
The 10--50\,GeV results show the quality of fit around the energies where the Totani25 excess peaks, and where it generally prefers to absorb a positive flux.

Figure~\ref{fig:diffuse_nlls} makes clear that the \texttt{p8r3} model provides the best fit to the Fermi data, as expected.
However, this is largely artificial: as reviewed in Sec.~\ref{sec:templates}, the construction of the \texttt{p8r3} model includes the addition of large-scale residuals.
Additionally, the \texttt{p8r3} model is constructed by sequentially fitting a series of spatial structures to the data, implying the actual quality of fit benefits from a number of floated parameters we cannot incorporate into the AIC.
We do not show results using this model elsewhere in this work as it is dangerous to search for large-scale features using a model that may have partly or wholly absorbed them, although we note that using the \texttt{p8r3} model does not remove the Totani25 excess.
Looking to other diffuse models, there is a general negative correlation between the quality of fit of the null model and the preference for the Totani25 excess.
Nevertheless, every diffuse model finds the excess, producing a floor in the fit improvement from including the DM annihilation template.

We also find that the best-fitting \AckermannDiffuse{} and \CholisDiffuse{} models achieve similar fit qualities when limiting to the data above 10\,GeV.
For the 1--50\,GeV energy range, the data prefer the best-fitting \AckermannDiffuse{} models.
However, the \CholisDiffuse{} set of diffuse models contains a subset of diffuse models that fit the data much more poorly than any other models considered, across both energy ranges.
As an example, the \CholisDiffuse{} set includes 7 diffuse models that use alternative HI and CO gas maps, resulting in the seven worst-fitting models in both energy ranges.
Additionally, 28 \CholisDiffuse{} diffuse models use a stronger local magnetic field (20\,$\mu$G) compared to that used by the \AckermannDiffuse{} models (5\,$\mu$G); all 28 produce a worse fit than any \AckermannDiffuse{} model in the 1--50\,GeV energy range.

In interpreting the results, it is also important to note the number of free parameters changes between models, although the AIC partly accounts for this.
Looking just at the null model, the \texttt{p8r3} fit has three fitted parameters per energy bin: the diffuse model, point sources, and isotropic emission.
All other models, with the exception of Model~J, fit six parameters per bin, as there are now two for the diffuse model, and we also add the Fermi bubbles and Loop~I emission.
For Model~J, the number increases to eleven in the Totani25 ROI, as we have seven parameters for the diffuse model itself.

\section{The Totani25 Excess in Earlier Halo Studies}
\label{app:revisit_ABC}

\begin{figure*}
\centering
\includegraphics[width=0.98\textwidth]{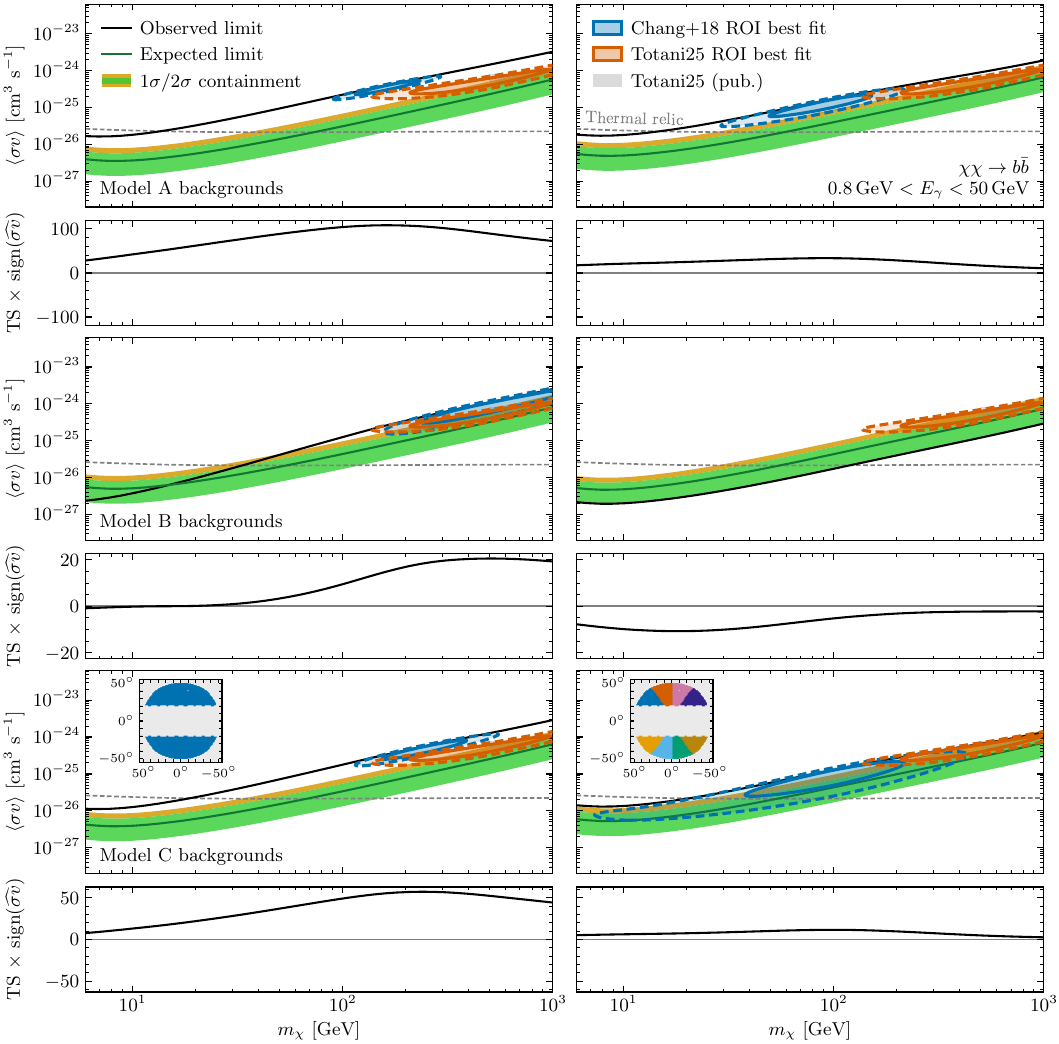}
\vspace{-0.2cm}
\caption{
Constraints from a recreation of the analysis from \Chang{} on the DM annihilation cross section to $b\bar{b}$ as a function of the DM mass.
As in that work, we include data between 0.8 and 50\,GeV.
The analysis is performed in a high-latitude ROI with $r<50^{\circ}$, masking out the Galactic plane at $|b|<20^{\circ}$.
The ROIs are shown in the insets in the bottom panels---for the left panels the full ROI shares a single background normalization, while for the right panels, the background normalization is independent in each azimuthal slice indicated on the inset.
The top, middle, and bottom rows correspond to the diffuse emission modeled with Model A, B, or C, respectively, all taken from Ref.~\cite{Fermi-LAT:2014ryh}.
The interpretation of all curves is as in Fig.~\ref{fig:gc_limits}, and we show both cross section versus mass and also the discovery TS multiplied by the sign of the best-fit annihilation cross section.
Both Model~A analyses find an excess at DM masses above $\sim$$100$\,GeV, although the excess is much reduced in significance in the sliced-ROI analysis.
Similarly, for Models B and C the sliced-ROI analyses find a smaller excess or deficit.
}
\label{fig:chang_recreation}
\end{figure*}

\Totani{} is the first analysis to claim the presence of a DM annihilation signal at high latitudes.
It is not, however, the first analysis to search for a signature of DM annihilation in the outer Galaxy.
In particular, \Chang{} used a similar bin-by-bin spatial analysis procedure to that adopted in this work and found varied evidence for an excess based on the choice of diffuse model.
In this appendix, we revisit the results of that work, with a few modifications, and conclude that their analysis choice to allow the diffuse model to vary independently in subregions of their full analysis ROI can effectively absorb the excess.

The \Chang{} analysis was performed in an ROI of $r<50^{\circ}$ and $|b|>20^{\circ}$, split further into eight azimuthal slices of equal angular area corresponding to intervals in spherical position angle $\phi$ about the Galactic center, defined through $\tan\phi=\tan b /\sin{\ell}$ in the northeastern quadrant; cf.~Eq.~\eqref{eq:FourierBessel}.
In recreating their ROI, we pick a boundary in $\phi$ that splits the intersection of the northeastern quadrant with the full ROI into two slices of equal angular area and construct the remaining six slices through the appropriate reflections into other quadrants.
The eight azimuthal slices are illustrated in the inset in the top-left corner of the bottom-right panel of Fig.~\ref{fig:chang_recreation}.

\Chang{} analyzed Fermi data in an energy range of 0.8 to 50\,GeV.
For their diffuse emission model, they considered the Fermi Pass 6 diffuse emission model (\texttt{p6v11}), along with Models A, B, and C from Ref.~\cite{Fermi-LAT:2014ryh}.
Unlike the \texttt{p8r3} model, \texttt{p6v11} does not contain residuals accounting for large-scale diffuse structures such as the Fermi bubbles, Loop~I, or the GCE.
With Models A and C, \Chang{} found a halo-like excess, while their analyses with Models B and \texttt{p6v11} preferred no excess.

In \Chang{}, the normalization of the diffuse emission model was allowed to vary independently in each azimuthal slice, a spatially flat Fermi bubbles template was allowed to vary independently in the north and south, and isotropic, DM halo-like, and point-source emission were each given a single global normalization.
Loop~I-like emission was not modeled.
In the analysis with Models A, B, and C, the diffuse emission model was split into gas-associated and IC emission, while in \texttt{p6v11}, gas and IC emission are tied together into a single template.

In our reproduction, we make the following modifications.
First, we find that the non-inclusion of Loop~I can lead to a spurious recovery of an NFW-like signal.
We construct a mock dataset by fitting a background model, including Loop~I, to data, and taking the best-fit model as our dataset; in other words, we perform an analysis using the Asimov dataset~\cite{Cowan:2010js}.
We then study the Asimov dataset, replacing the Loop~I template with our DM annihilation template in the analysis.
As an extreme case, conducting this procedure with the Model~B background on the unsliced ROI, the mock analysis prefers a $\sim$$30$\,GeV DM particle annihilating to $b\bar{b}$ at a discovery TS of 88.
We see similar results on the unsliced ROI with Models A and C.
The sliced analyses on the mock dataset reduce the spurious signal recoveries to discovery TS values of 1 to 3, depending on the diffuse emission model.
We therefore include Loop~I in our spatial model for these analyses.

Second, we do not consider the use of \texttt{p6v11}, since this diffuse emission model was fit to data that included the analysis ROI.
Fitting to data in the analysis ROI and then freezing the relative normalization of model components can absorb signal into the background model.
We illustrate this point with an extreme example---we first construct a similar Asimov dataset as above with Model~J, then inject DM signals of various masses into this mock dataset.
The DM signal is injected with an annihilation cross section five times the expected 1$\sigma$ sensitivity of an Asimov analysis.
We then fit Model~J to this signal-injected dataset and sum the fitted gas and IC templates for use as a single diffuse template.
A reanalysis of the signal-injected dataset with this single frozen diffuse emission template recovers only 34--43\% of the injected signal at four DM masses between $\sim$40 and $\sim$500\,GeV.
Repeating with Models A, B, and C, however, the injected signal is fully recovered.

Third, we use a different point source masking procedure than \Chang{}.
\Chang{} masked all 3FGL point sources out to the 95\% containment of the PSF.
In our recreation, we use the same point- and extended-source mask as in the main text of this work.

In Fig.~\ref{fig:chang_recreation}, we show results for DM annihilation to $b\bar{b}$ with Models A, B, and C.
The left panels show results from the analyses in the unsliced ROI, while the right panels show results allowing the diffuse model normalizations to vary in the eight azimuthal slices.
The various curves have an identical interpretation to those in Fig.~\ref{fig:gc_limits}.

The unsliced analyses with Models A, B, and C find excesses with a discovery TS of 108, 21, and 56, respectively, at best-fit DM masses of 160, 520, and 270\,GeV.
For Models A and C, the sliced analyses reduce the discovery TS values to 34 and 12 at DM masses of 94 and 108\,GeV.
With Model~B, the sliced analysis finds no significant excess, with a preference for a negative DM annihilation cross section at all DM masses.
We note that non-inclusion of Loop~I in the analysis leads to either a larger excess or smaller deficit in all six combinations of diffuse model and ROI slicing choice.
For example, the unsliced Model~A analysis sees a maximum TS increase from 108 to 279 when not including a Loop~I model, and the sliced Model~B deficit's TS falls from 12 to 6.

Our results for the sliced analyses with Models A and C are in qualitative agreement with \Chang{}, with both our analyses and that work finding excesses corresponding to best-fit DM masses $\sim$$100\,{\rm GeV}$ and annihilation cross sections $\sim$$10^{-25}\,{\rm cm}^3\,{\rm s}^{-1}$.
With Model~B, \Chang{} found no significant excess and 95\% upper limits within their expected 95\% containment band, while our analysis finds a deficit; our corresponding upper limit is therefore power constrained following Ref.~\cite{Cowan:2011an} and lies at the bottom of our expected 68\% containment band.

We conclude that the analysis procedure of \Chang{} finds similar high-energy halo-like excesses to the one recovered in the Totani25 ROI, but the sliced-ROI analyses have sufficient freedom in the diffuse modeling to absorb some or all of the excess.
There is also likely an interplay in the sliced analysis with other components in the region such as the cocoons; cf.~the discussion of the variation with regions in Sec.~\ref{sec:Bubble_Interplay} and App.~\ref{app:subregions}.
We additionally conclude that using a diffuse model with gas and IC relative normalizations frozen at their values fit to the data can lead to the non-recovery of signals.

\section{Construction of Model~J}
\label{app:modelJ}

In this appendix, we provide the full details of how we constructed Model~J, which is our custom realization of the Fermi \texttt{p8r3} diffuse model, designed to be more applicable for analyzing large-scale diffuse emission.\footnote{The full set of Model~J templates are publicly available and can be downloaded \href{https://github.com/joshwfoster/ModelJ}{here \faGithub}.}
The gas maps used for Model~J trace the three phases of the interstellar gas that produce $\pi^0$-decay and bremsstrahlung emission: atomic hydrogen (HI) traced by its 21-cm line, molecular hydrogen that is traced by the CO $J=1\to0$ line (referred to as CO gas hereafter), and gas observed in neither line, known as the dark neutral medium (DNM), traced by its dust.
A separate template is used to model the high-latitude HI at velocities incompatible with Galactic rotation, the high-velocity clouds (HVCs).
Each map is built from a public survey of the interstellar medium: HI4PI for HI, the CfA composite survey and the Planck CO map for CO, and the Planck dust optical depth for the DNM.
These components follow those of \texttt{p8r3}, and their construction follows the technical note of Ref.~\cite{Fermi-LAT:2019IEM} except where noted below.

We take HI gas maps from the HI4PI all-sky survey~\cite{Bekhti:2016fcs}, provided as 21-cm brightness temperatures as a function of Galactic position and of the line-of-sight (LOS) velocity relative to the local standard of rest, $v_\mathrm{LSR}$, in channels of 1.29\,km\,s$^{-1}$.
We convert brightness temperatures to HI column densities assuming a spin temperature of 300\,K, as in \texttt{p8r3}, and use $v_\mathrm{LSR}$ to compute a Galactocentric radius for each velocity channel from the rotation curve of Ref.~\cite{Sofue:2015xpa}.\footnote{This procedure alone does not fully specify all channels.
Channels whose velocities imply a smaller Galactocentric radius than can be reached along the LOS are assigned the minimum LOS radius.
If a channel's velocity implies a height above the Galactic plane that exceeds a radius-dependent maximum -- three times the half-thickness of the HI layer plus the amplitude of the warp beyond 12\,kpc~\cite{2009ARA&A..47...27K} -- then we assume it corresponds to nearby gas whose motion is not dominated by circular rotation; such channels are assigned to the local ring.
Within $10^\circ$ in longitude of the Galactic center and anticenter, where circular rotation provides no kinematic discrimination, the column of each ring is interpolated in longitude across the gap at fixed latitude, conserving the total column, as in \texttt{p8r3}.}
(In deriving this curve, Ref.~\cite{Sofue:2015xpa} used a solar distance from the Galactic center of $R_0 = 8$\,kpc and a circular rotation speed at the solar radius of $\Theta_0 = 238$\,km\,s$^{-1}$.)
Unlike \texttt{p8r3}, which fits a line profile to each spectrum and assigns each line as a whole to the ring of its central velocity, we assign the column of every velocity channel separately.
We then assign the HI column density from each channel to one of 10 Galactocentric rings, with edges at Galactocentric radii of 0, 0.15, 0.6, 2, 4, 6, 7, 9, 12, 15, and 35\,kpc.
We number the rings from the Galactic center outwards.
As in \texttt{p8r3}, the two innermost rings carry no HI template of their own; their small column is folded into the 0.6--2\,kpc ring, leaving eight HI ring templates, each of which forms a separate spatial template in our fitting procedure.
A subcomponent of HI emission with $|b|>10^{\circ}$ and $|v_\mathrm{LSR}|>90$\,km\,s$^{-1}$, the conventional threshold for high-velocity clouds~\cite{1997ARA&A..35..217W}, does not follow expectations from Galactic rotation and is separated into its own template.
About half of its column belongs to the Magellanic System, {\it i.e.} the Magellanic Clouds, Bridge, Stream, and Leading Arm~\cite{Nidever:2007sf,D_Onghia_2016}; the high-velocity complexes C and A~\cite{1997ARA&A..35..217W} and high-velocity gas of the outer Galaxy at low latitudes make up the rest.
The separation of this subcomponent is not part of the \texttt{p8r3} procedure, in which every line is assigned to a ring.

The CO gas map comes primarily from the CfA survey of the 2.6\,mm CO $J=1\to0$ transition~\cite{Dame:2000sp}; this survey covers the Galactic plane and local high-latitude molecular clouds and provides brightness temperatures in longitude, latitude, and $v_\mathrm{LSR}$ channels of 1.3\,km\,s$^{-1}$.
We follow the same procedure as for HI to assign the velocity-integrated intensity, $W_{\rm CO}$, from each channel to Galactocentric rings with the same edges as for HI, with a thinner height limit for the molecular layer.
The outermost ring contains almost no CO and is merged with its neighbor, so that the last CO template spans 12--35\,kpc and there are 9 CO ring templates.
Where there exist gaps in the CfA survey coverage, we fill in $W_{\rm CO}$ from the Planck Type 3 CO map~\cite{Planck:2013fzw}, keeping pixels detected at more than $5\sigma$ and scaling the Planck intensities onto the CfA scale with a linear fit in the region covered by both.
Since the Planck map contains no velocity information, we assign all the filled emission to the local 7--9\,kpc ring template.
We note that filling in emission with the Planck map is an additional departure from \texttt{p8r3}.

Finally, we model the DNM with the Planck GNILC map of the dust optical depth at 353\,GHz~\cite{Planck:2016frx}.
Since dust traces the total gas column, the part of the optical depth not accounted for by the HI and CO maps measures the gas seen in neither line.
We fit the optical depth over $|b|>5^\circ$ with a non-negative linear combination of the HI rings, the CO rings, and the HVC map, with rings that contribute little at high latitude sharing a coefficient, plus a constant.
The residual over the whole sky, converted to an equivalent hydrogen column density with the fitted dust-to-gas ratio of the local ring, is split by sign into two additional templates, as in \texttt{p8r3}.
The positive residual is the DNM proper; the negative residual, which arises where the HI or CO maps overpredict the dust, is a column-density correction rather than a physical component, and its coefficient is allowed to take either sign.

In addition to these 20 gas templates, Model~J includes ten IC templates, one for each Galactocentric ring, following the \texttt{p8r3} prescription of a single \texttt{GALPROP} model subdivided into the gas rings with one normalization per ring.
We compute them with \texttt{GALPROP} v56~\cite{Porter:2017vaa}, the version used for \texttt{p8r3}, with the cosmic-ray injection and propagation parameters of the \texttt{S\_LZ\_6R\_30T\_150C\_2} model of \AckermannDiffuse{}.\footnote{This model uses the pulsar distribution of Ref.~\cite{Lorimer:2006qs} as the cosmic-ray source distribution, a cosmic-ray halo of half-height 6\,kpc and radius 30\,kpc, a diffusion coefficient of $8.0\times10^{28}$\,cm$^2$\,s$^{-1}$ at 4\,GV with index 0.33, and diffusive reacceleration with an Alfv\'en speed of 35\,km\,s$^{-1}$.
Our run reproduces the all-sky IC intensity of the published model to 1\%.}
We also model emission from the Sun and Moon, averaged over the mission, with the \texttt{Fermitools} solar-system templates.

The large number of diffuse emission templates in Model~J results in at times challenging spatial degeneracies when fitting in small ROIs.
We therefore limit the number of templates fit in a given ROI through a ring-tying procedure.
Templates whose \texttt{GALPROP}-predicted counts account for less than 2\% of the observed counts between 1\,GeV and 50\,GeV are either tied to the nearest ring of the same type that passes this 2\% threshold (for gas and IC rings) or removed (all other templates).
If no ring of a given type crosses this threshold, every ring of that type is tied together.
In the Galactic center ROI, this prescription ties IC rings 0--2 and 4--9, HI rings 2--4 and 6--9, and CO rings 0--8.
The HVC, Sun, and Moon templates are removed, and both DNM templates are kept.
In the Totani25 ROI, the procedure ties IC rings 0--4 and 6--9, HI rings 2--9, and CO rings 0--8.
Once again, the HVC, Sun, and Moon templates are removed, and both DNM templates are kept.

\section{Extended Morphology Tests of the Totani25 Excess}
\label{app:extended_morph}

In this appendix, we present additional tests related to the morphology of the Totani25 excess.
These tests break into three categories: consistency checks of the excess across subregions of the Totani25 ROI, Fourier--Bessel modulation of the excess including a larger number of modes than used in the main text, and a study of the response of the north-south asymmetry of the excess to different models for the southern cocoon.
Our findings are as follows.
First, the strength of the excess systematically varies in different subregions of the Totani25 ROI in a manner that is uncharacteristic of a robust DM signal.
Second, when allowing for higher Fourier--Bessel modes, the Totani25 excess continues to vary away from the spherically symmetric picture expected for DM and picks out sharp features such as the southern cocoon.
The GCE also shows more structure, but remains roughly concentrated towards the Galactic center.
Third, modeling the southern cocoon explicitly reduces the north-south asymmetry of the Totani25 excess.

\subsection{Consistency Across Subregions}
\label{app:subregions}

Here we study how the excess varies as we adjust the region we study it in, complementing the north-south test of Sec.~\ref{sec:NS} and extending the analyses in Refs.~\cite{Cholis:2026rba,Abazajian:2026zgg}.
These tests follow from a simple expectation: if the excess is a genuine DM signal within the Fermi data, and our background modeling systematics are under control, the inferred spectrum of the excess should remain consistent as we alter the region within which it is studied.
For example, as we perform the analysis in regions progressively farther from the Galactic center, where the DM annihilation signal is expected to be brightest, we would expect the statistical preference for the excess to decrease.
The spectra should remain consistent within the enlarged errors, however.
Reference~\cite{Calore:2014xka} subjected the GCE to tests of this nature, which it famously passed.
As already seen in Sec.~\ref{sec:NS}, the Totani25 excess fails this test when comparing fits in the northern and southern hemispheres.
Before proceeding, we recall that, as discussed in Sec.~\ref{sec:templates}, the plotted DM spectra from fits in various ROIs correspond to the model prediction averaged over the full Totani25 ROI.

\begin{figure*}
\centering
\includegraphics[width=0.98\textwidth]{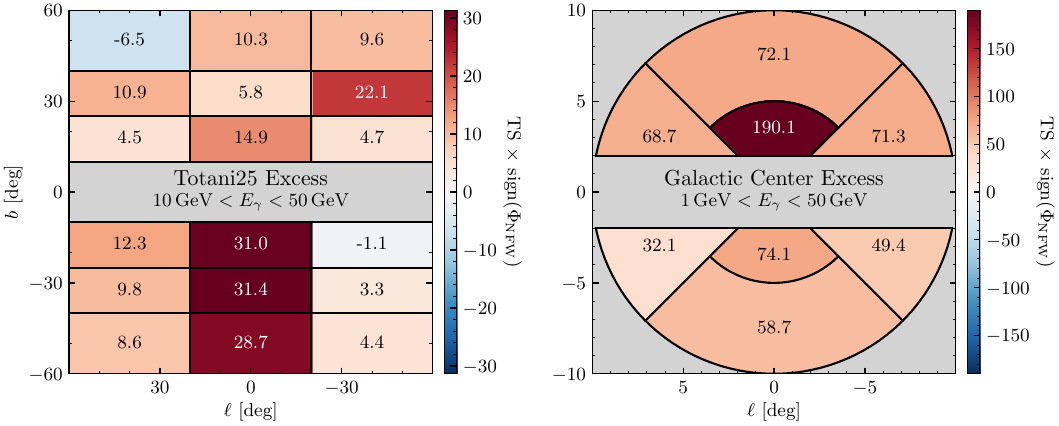}
\vspace{-0.2cm}
\caption{The significance of a DM template within individual subregions at high latitudes and energies (left) and in the inner Galaxy and lower energies (right).
In each case the DM template is given an individual spatial degree of freedom for each region, whereas all background models retain only a single spatial normalization across the sky.
The diffuse emission is treated with Model~J and we continue to float each template independently across energy bins.
In each case the significance as quantified by TS -- defined as the change in $2\ln \mathcal{L}$ obtained by including the DM template -- is multiplied by the sign of the best-fit flux.
}
\vspace{-0.3cm}
\label{fig:cartesian_tiles}
\end{figure*}

\vspace{0.2cm}
\noindent {\bf Cartesian Tiles, Annuli, and Azimuthal Slices.}
%
To further explore the morphology of the excess, we split the Totani25 ROI into 18 equally sized Cartesian tiles and perform a fit with a DM-annihilation signal free to float independently in each tile; the relative background normalizations are shared across tiles.
For these tests, we use Model~J to describe the diffuse emission.
We limit this analysis to energies between 10 and 50\,GeV to focus on where the Totani25 excess is most prominent.
The left panel of Fig.~\ref{fig:cartesian_tiles} illustrates the results of this fit, showing the change in $2\ln \mathcal{L}$ in each tile between the best-fit signal model and the best-fit null model, multiplied by the sign of the best-fit, energy-integrated signal flux, $\Phi_{\rm NFW}$.
There exists a clear north-south asymmetry driven by the central southern longitude strip, where the excess is detected with almost equal significance at each latitude; outside this strip there is no consistent pattern to the flux detections.
The figure has qualitatively similar features to Fig.~\ref{fig:morph_map}.

To provide a reference point for this test, we show a similar analysis performed for the Galactic center region in the right panel of Fig.~\ref{fig:cartesian_tiles}.
For this analysis, also with Model~J, we use energies between 1 and 50\,GeV so as not to remove the peak of the GCE spectrum.
We then split the ROI into the annuli and azimuthal slices indicated in the figure.
In the Galactic center as well, we see asymmetries (cf.~Fig.~\ref{fig:morph_map}); however, every subregion contains a high-significance positive detection that generally decreases away from the Galactic center.

\begin{figure}
\centering
\includegraphics[width=0.49\textwidth]{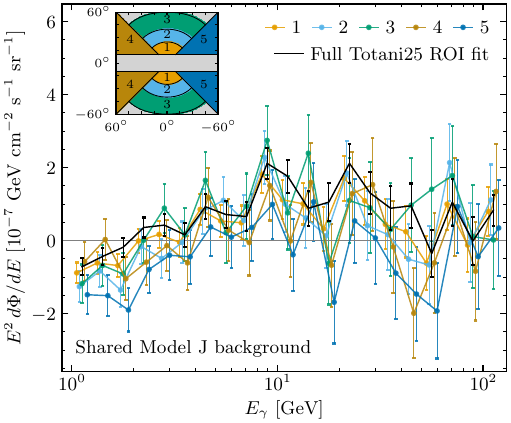}
\vspace{-0.5cm}
\caption{The best-fit NFW DM annihilation fluxes in each of five subregions of the Totani25 ROI, fitted with a shared Model~J background.
The five subregions are indicated in the inset in the top-left corner.
We additionally overlay the best fit from the full Totani25 ROI in black.
As in Fig.~\ref{fig:NS_spectra}, we rescale the flux in each subregion by the ratio of the average $J$-factor in the Totani25 ROI to that of the subregion such that a consistent DM signal would yield the same normalized flux in all subregions.
Points are drawn slightly offset from each other within each energy bin for visibility.
The fluxes have a similar shape across subregions but are systematically shifted, being lowest in the western wedge (region 5).
}
\vspace{-0.5cm}
\label{fig:ccw_rois}
\end{figure}

As another variation, we consider in Fig.~\ref{fig:ccw_rois} the robustness of the inferred spectrum for the Totani25 excess across five north-south symmetric subregions of the high-latitude ROI.
We construct two triangular regions corresponding to $|b|<|\ell|$ in the east and west hemispheres, respectively, and three additional annuli with $|b|>|\ell|$ and $r<25^{\circ}$, $25^{\circ}<r<40^{\circ}$, and $40^{\circ}<r<60^{\circ}$, respectively.
All fits are done with Model~J backgrounds.
If all background parameters are allowed to float separately in each of the five regions, the fit in each of these small ROIs becomes highly unconstrained; the fits result in large variations between the inferred spectra by a factor of up to 5 relative to the full ROI fit, with correspondingly large uncertainties.
The resulting spectra in the smaller ROIs additionally have shapes inconsistent with the spectral shape from the analysis over the full ROI.
We instead show the results from a similar procedure to that used for Fig.~\ref{fig:cartesian_tiles}, fixing the relative background normalizations between subregions and allowing the $J$-factor model to float separately in each region.
As usual, the spectra in Fig.~\ref{fig:ccw_rois} are the fluxes the extracted normalizations in each subregion would predict averaged across the full Totani25 ROI.
Each DM annihilation flux maintains roughly the same shape as the Totani25 ROI flux but with systematic shifts; the flux is lowest in the western wedge, where it is consistent with zero between 10 and 50\,GeV.
For reference, we show the flux extracted from the fit over the full Totani25 ROI.
These results show that the excess is not confined to any of the five regions tested here.

\begin{figure*}
\centering
\includegraphics[width=0.98\textwidth]{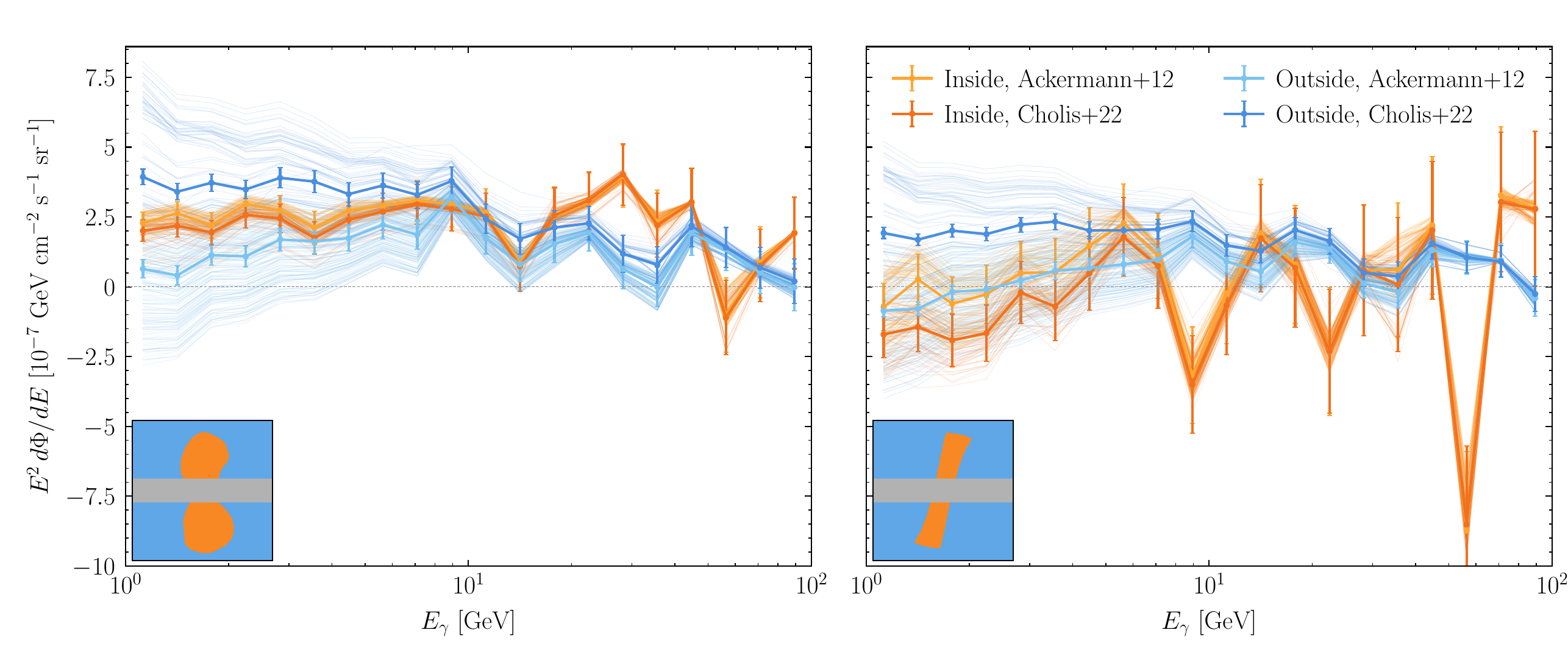}
\vspace{-0.5cm}
\caption{(Left) The spectra associated with the DM NFW template when a fit is restricted to inside (orange) or outside (blue) of the Fermi bubbles.
(Right) An identical analysis, but performed inside or outside of the jet region discussed in Ref.~\cite{Su:2012gu}.
As usual, spectra are normalized to the common region of $|\ell|<60^\circ$ and $10^\circ<|b|<60^\circ$, so that under the DM hypothesis we would expect consistent spectra (within errors) between regions.
Results are shown for 128 diffuse models from \AckermannDiffuse{} and 80 from \CholisDiffuse{}.
}
\vspace{-0.5cm}
\label{fig:jet_spectra}
\end{figure*}

\vspace{0.2cm}
\noindent {\bf Bubble-Motivated Slices of the Region.}
%
The Fermi bubbles are large-scale features spanning a range of latitudes out to $\sim$50$^\circ$ and continuing into the inner Galaxy~\cite{Fermi-LAT:2017opo,Herold:2019pei}.
With their broad extent and exact origin yet to be established, the spatial templates used for the Fermi bubbles are ad hoc geometric templates instead of first-principles model predictions.
Accordingly, a data analysis with mismodeled Fermi bubbles templates could place contributions from other large-scale emission mechanisms on the sky into the bubble-associated flux.
A classic example of this is the early work of Refs.~\cite{Hooper:2013rwa,Huang:2013pda}: by dividing the bubbles into latitude slices those authors found at lowest latitudes the bubbles template absorbed a spectral component consistent with the GCE, work which later solidified the picture that the GCE extended from the very center of the Galaxy into the inner Galaxy.

As a test for whether the Fermi bubbles and a proposed jet-like feature with similarly unestablished origin (see Ref.~\cite{Su:2012gu}) have nontrivial interplay with the Totani25 excess, we consider how the excess varies inside and outside the geometric containment of these features.
We note at the outset, however, that as compared to the GCE, spectrally distinguishing contributions from the Totani25 excess and Fermi bubbles is less clear-cut; see Fig.~\ref{fig:dm_bub_spectra} and the discussion in Sec.~\ref{sec:Bubble_Interplay}.
To perform the test, we return to the Totani25 ROI of $|\ell|<60^\circ$ and $10^\circ < |b| < 60^\circ$, which contains the entire outer extent of the bubbles.

As a first test in this region, we compare the DM annihilation spectrum extracted from the data analysis inside and outside the Fermi bubbles.
Here, we let the background float independently in the two regions.
The results are shown in the left panel of Fig.~\ref{fig:jet_spectra} for the 208 diffuse models from \AckermannDiffuse{} and \CholisDiffuse{}.
As before, we normalize the fluxes to what the fitted amplitudes would predict averaged over the full Totani25 ROI.
Instead of consistent spectra between the two regions, we find that the Totani25 excess has a noticeably larger amplitude around its peak inside the bubbles.
However, all models still see emission outside the bubbles near 20\,GeV.
Finally, we note that below 10\,GeV, the spread in the extracted emission across diffuse models is smaller inside the bubbles than outside.
At $\sim$1\,GeV, the spread between the 16th and 84th percentiles of the \CholisDiffuse{} diffuse backgrounds is eight times larger outside the bubbles than inside, while for the \AckermannDiffuse{} models, the spread outside the bubbles is four times larger.
This suggests that the large spread in predictions across diffuse models below 10\,GeV, see {\it e.g.}~Fig.~\ref{fig:diffuse_specs}, is driven by the region outside the bubbles.

In a follow-up study of the Fermi bubbles, Ref.~\cite{Su:2012gu} reported evidence for a jet-like feature in the data.
Without weighing in on the existence of such a feature, we repeat the above procedure to test the interplay of the jet region with the Totani25 excess.
The geometric outline of the jet region is shown in the inset at the bottom left of the right panel of Fig.~\ref{fig:jet_spectra}.
The resulting spectra are shown in the right panel of Fig.~\ref{fig:jet_spectra}: inside the jet region the spectrum is highly unstable, including around 20\,GeV.
We note that when the spectrum of the excess oscillates between large negative and positive values rapidly in the jet, the shifts are compensated by the IC and Loop~I emission.
This likely reflects the fit being unable to separate the NFW template from the IC and Loop~I templates within such a narrow region.

These tests show that the Totani25 excess is brighter within the Fermi bubbles around its peak, although it is not confined to them.
Whether a modification of the bubbles can absorb the emission is studied directly in Sec.~\ref{sec:Bubble_Interplay}.

\subsection{Higher-Order Fourier--Bessel Modulations}

\begin{figure*}
\centering
\includegraphics[width=\textwidth]{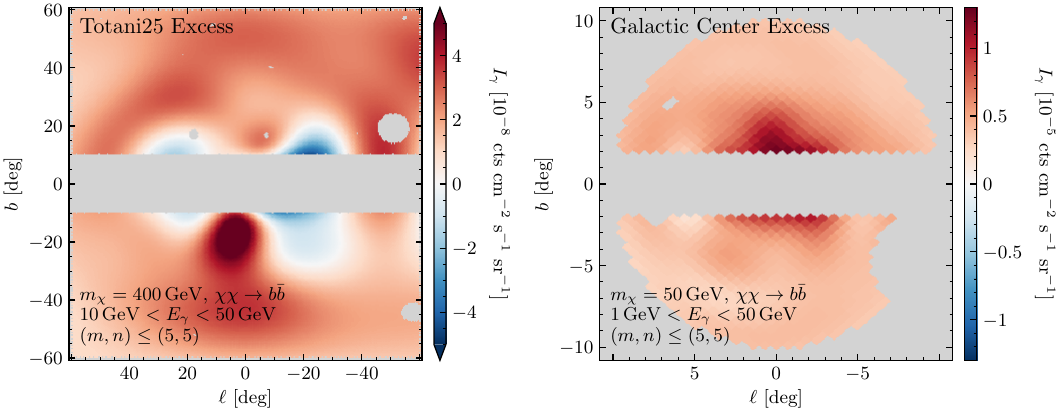}
\vspace{-0.7cm}
\caption{A Fourier--Bessel modulation of the Totani25 excess (left) and GCE (right), exactly as in Fig.~\ref{fig:morph_map}, except now including azimuthal orders to $m\leq5$ and radial orders up to $n\leq5$.
We find additional structure to the GCE, but the flux is still concentrated towards the Galactic center.
For the Totani25 excess, the emission is dominated by non-rotationally-symmetric features.}
\vspace{-0.5cm}
\label{fig:morph_large_modes}
\end{figure*}

This subsection contains extended results from the Fourier--Bessel-modulation templates of Sec.~\ref{sec:FB}.
In Fig.~\ref{fig:morph_large_modes}, we show the spatial intensity maps for the GCE and Totani25 excess, including modes up to azimuthal order $m\leq5$ and radial order $n\leq5$; this is the direct analog of Fig.~\ref{fig:morph_map}, which showed only up to $m,n\leq 2$.
The Totani25 excess is shown in the left panel with a DM spectrum from a 400\,GeV particle annihilating to $b\bar{b}$ and using data between 10 and 50\,GeV in energy.
As higher modes are added, the excess continues to change in shape, clearly picking out, for example, the southern cocoon and other features that could be associated with the edges of the bubbles, Loop~I, or IC mismodeling.
The addition of modes up to this order increases the total flux associated with the DM spectrum sufficiently that it is now the \textit{dominant} emission component in the data for energies above 20\,GeV.
We take the fact that a flexible template with a hard spectrum absorbs the majority of the flux as indicative of large-scale mismodeling in this ROI at these energies.

We compare this finding to the right panel, which instead shows results in the Galactic center, fixing a DM spectrum associated with a 50\,GeV particle annihilating to $b\bar{b}$ and using data between 1 and 50\,GeV in energy.
The excess remains close to rotationally symmetric, albeit with various small-scale features.
See Sec.~\ref{sec:FB} for further discussion.

\subsection{The Southern Cocoon and the North-South Asymmetry}
\label{app:cocoon}

\begin{figure}
\centering
\includegraphics[width=0.48\textwidth]{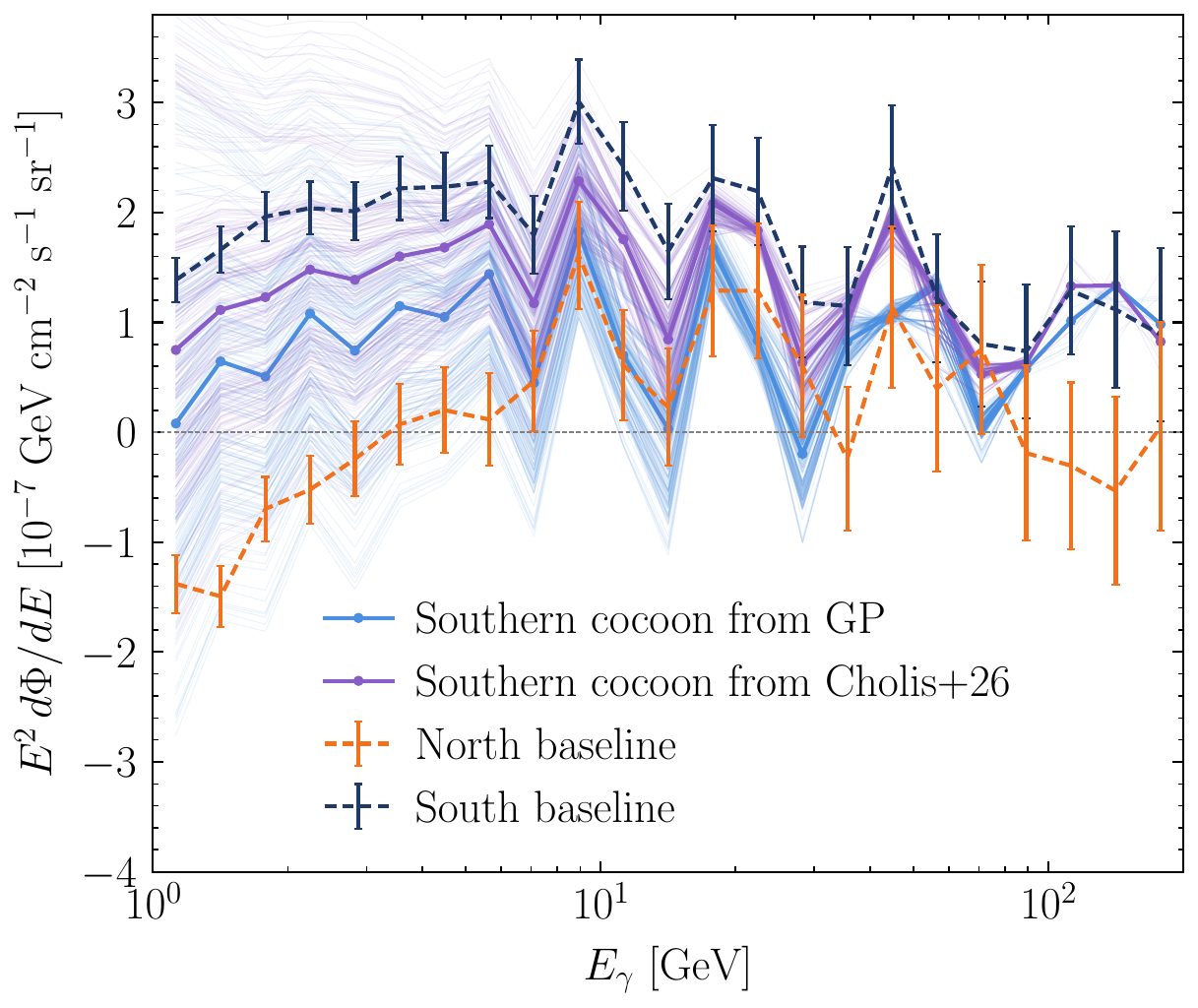}
\vspace{-0.7cm}
\caption{The impact of modeling the southern cocoon on the observed asymmetry of the Totani25 excess.
The dashed ``baseline'' curves (orange and navy blue) are the medians from Fig.~\ref{fig:NS_spectra} over the 208 diffuse models from \AckermannDiffuse{} and \CholisDiffuse{}, obtained without a cocoon template.
Focusing then just on the southern region ($-60^\circ<b<-10^\circ$ and $|\ell|<60^\circ$), we repeat the analysis across that set of diffuse models but including a model for the southern cocoon derived from our GP (light blue) or that from \CholisCocoon{} (purple).
In both cases the recovered southern flux is reduced, and especially in the case of the GP model there is now consistency between the excess in the north and south.}
\vspace{-0.5cm}
\label{fig:cocoon_NS}
\end{figure}

Focusing on the brightest feature in the bubbles morphology of Fig.~\ref{fig:bubbles_modulation}, the southern cocoon, we return to the question of the north-south asymmetry of the signal explored in Sec.~\ref{sec:NS}; in particular, see Fig.~\ref{fig:NS_spectra}.
From a GP used to study the morphology of the excess, we can create a template for the southern cocoon by taking the portion of the GP ($\rho=10^\circ$) with pixels whose median flux exceeds twice the median over the whole ROI and restricting to the region around the southern cocoon.
(See the middle panel of Fig.~\ref{fig:gp_dm_spec} for the map we use to extract this.)
Adding a cocoon template reduces the asymmetry.
With the template obtained from our GP analysis, the fluxes in the two hemispheres become consistent between 10 and 50\,GeV, while the cocoon template of \CholisCocoon{} has a smaller effect, and with it the southern flux remains above the northern flux in most bins (see Fig.~\ref{fig:cocoon_NS}).
Including the GP-derived cocoon template reduces the southern NFW flux by $\sim$40\%, even though the cocoon footprint contains only $\sim$32\% of the expected southern DM flux for the NFW profile.
Our template is, however, extracted from a fit to the excess itself, so we should expect it to absorb some of the excess, although the map is visually similar to the cocoons.
If the asymmetry is attributed to the cocoon, the north-south test by itself no longer disfavors DM.

From Fig.~\ref{fig:gp_dm_spec} it is apparent that the feature the GP most clearly models is the southern cocoon.
We also test what the GP morphology looks like if the background model includes the \CholisCocoon{} model for the cocoon.
In this case, the map looks similar to Fig.~\ref{fig:gp_dm_spec}, indicating that the \CholisCocoon{} cocoon is not completely capturing the emission around that region for our set of templates.
Nonetheless, even in this case, the GP map of the Totani25 excess does not look like DM annihilation.

Using our new southern cocoon template, we find a spectral index of $\sim$$2.0$ for the cocoon using Model~J; this is consistent with the spectral index of the bubbles, $1.9\pm0.2$, from Ref.~\cite{Fermi-LAT:2014sfa}.
Nevertheless, while the addition of the cocoon template alleviates the north-south asymmetry, neither it nor the modulated bubbles remove the preference for an excess, as Fig.~\ref{fig:cocoon_NS} shows.
We conclude that although the Totani25 excess varies considerably as a function of how we model the bubbles, we cannot fully attribute it to a feature of their emission.

\section{Gaussian Process Modeling Method}
\label{app:GP}

This appendix outlines our procedure for implementing a GP model to infer the Totani25 excess morphology shown in Fig.~\ref{fig:gp_dm_spec}, as described in Sec.~\ref{sec:GP_excess}, and the bubbles morphology shown in Fig.~\ref{fig:bubbles_modulation}, as described in Sec.~\ref{sec:Bubble_Interplay}.
Our approach closely follows Ref.~\cite{Ramirez:2024oiw}, where the GP method was applied to the GCE, and we refer there for further discussion of the method.
Our focus is primarily to highlight how our particular approach differs, with the most important differences being that we incorporate both energy information and the ROI spherical geometry in our analysis, but we do not perform a hyperparameter optimization of the amplitude or correlation scale that are used to specify the GP.

Fundamentally, the GP is a generalization of joint multivariate Gaussian probability distributions to infinite dimensions.
For a given map, each point is represented by a Gaussian random variable whose covariance with other points, and hence smoothness across the sky, is determined by a kernel function.
In this work, we use a Mat\'ern-3/2 kernel, given by
\begin{equation}
\begin{split}
K(\mathbf{x},\mathbf{x}')
= &\left(1+\sqrt{3}\,\frac{\|\mathbf{x}-\mathbf{x}'\|}{\rho}\right)\\
&\times \exp\!\left(-\sqrt{3}\,\frac{\|\mathbf{x}-\mathbf{x}'\|}{\rho}\right)\!,
\end{split}
\label{eq:matern32}
\end{equation}
where $\mathbf{x}\equiv(180^\circ/\pi)\,\hat{\mathbf n}$, with $\hat{\mathbf n}$ the unit direction vector of a pixel, so that the chord distance $\|\mathbf{x}-\mathbf{x}'\|$ between two pixels is in degrees, and $\rho$ is the correlation scale, also in degrees.
As our ROI is large enough that the spherical geometry can be important, we use the 3D chord distance rather than the flat-sky measure considered in Ref.~\cite{Ramirez:2024oiw}.
We consider results for correlation scales $\rho = 7^\circ,$ $10^\circ$, and $15^\circ$; the bubbles morphology test in Fig.~\ref{fig:bubbles_modulation} and the cocoon template used in Fig.~\ref{fig:cocoon_NS} both use $\rho = 10^\circ$.
Reference~\cite{Ramirez:2024oiw} fit the correlation scale simultaneously with the other model parameters and found that a correlation scale of around $10^\circ$ yielded the best performance; this finding motivates the choice of correlation scales we consider.
We show results with the three correlation scales for the Totani25 excess in Fig.~\ref{fig:gp_dm_spec}, and find that the same visual features are picked up on in all three cases.

When performing GP analyses, we choose to fix the amplitude of the kernel to be 1.
At each pixel $p$, we define the log-rate, $f_p$, whose exponential gives the flux contributed by the GP component in that pixel.
In other words, the map $e^{f_p}$ forms a spatial template for the excess.
We fit the GP on a subset of the pixels, called the inducing points.
$\mathbf{u}$ is the vector of GP deviations from the mean at the inducing points, with prior $\mathcal{N}(0,K_{uu})$.
We decompose $f_p$ as follows,
\begin{equation}
f_p = m_0+\ln T_p+k_{pu}K_{uu}^{-1} \mathbf{u},
\end{equation}
where $m_0$ is a constant log-normalization shared across all pixels, $T_p$ is the template about which the GP fluctuates, such that the prior mean of the log-rate is $m_0+\ln T_p$.
For the Totani25 excess, $T_p\equiv T(\hat{n}_p)$ is the NFW $J$-factor map of Sec.~\ref{sec:FB} evaluated at pixel $p$, so that with $\mathbf{u}=0$, the GP template is proportional to the NFW template, and the GP acts as a multiplicative modulation of it, $e^{f_p}=e^{m_0}\,T_p\,e^{k_{pu}K_{uu}^{-1}\mathbf{u}}$.
For the bubbles, $T_p=1$, recovering a constant prior mean, $m_0$.
The covariance matrix between the inducing points is $K_{uu}$ and $k_{pu}$ is a row vector with length given by the number of inducing points; the $i^\mathrm{th}$ component is given by $[k_{pu}]_i = K(\mathbf{x}_p, \mathbf{x}_{u_i})$, where $\mathbf{x}_p$ is the position of the pixel and $\mathbf{x}_{u_i}$ is the position of the $i^\mathrm{th}$ inducing point.
We place the inducing points at fixed locations using a Fibonacci-sphere lattice with approximately $4.5^\circ$ spacing when using $\rho=10^\circ$ and $\rho = 15^\circ$, and $3.5^\circ$ spacing when using $\rho=7^\circ$.
We then use the kernel to determine the conditional mean of the log-rate at each pixel given the inducing-point values.
We approximate the joint posterior on the inducing-point values and template normalizations given the data using the stochastic variational inference approach outlined next.

The process of jointly fitting the GP and background templates to the data through learning the approximate posterior can be described in three main steps.
(i) First, we construct a Poisson likelihood over pixels and energy bins, fixing the GP spectral shape across bins as for the Fourier--Bessel modulation (see Sec.~\ref{sec:likelihoods}).
For the bubbles, we use a power law such that $d\Phi/dE \propto E^{-1.9}$, and when modeling the Totani25 excess, we use the spectral shape of 400\,GeV DM annihilating to $b \bar{b}$.
Then, we can convert the log-rate of the GP to counts and combine this with the background templates to obtain the overall Poisson mean.
The same spatial field for the GP is shared across all energy bins, while the background templates have independent normalizations per bin.
As in a conventional template fit, the likelihood captures how well the model accounts for the data.
(ii) Next, the Poisson likelihood is combined with the GP prior, $\mathbf{u} \sim \mathcal{N}(0,K_{uu})$.
The resulting posterior is analytically intractable, so it is approximated by maximizing the evidence lower bound (ELBO),
\begin{equation}
\begin{split}
\mathrm{ELBO}(\phi, m_0; \theta) = \mathbb{E}_{q_\phi(\mathbf{z})} &\big[\! \ln p(\mathbf{y}|\mathbf{z}, m_0) \\
&+\ln p_\theta(\mathbf{z}) - \ln q_\phi(\mathbf{z})\big].
\end{split}
\end{equation}
Here, $p(\mathbf{y}|\mathbf{z},m_0)$ is the likelihood, $p_\theta(\mathbf{z})$ is the joint prior on the GP inducing points and template normalizations, and $q_\phi(\mathbf{z})$ approximates the unknown joint normalized posterior which we would like to estimate.
Both the observed data, $\mathbf{y}$, and the GP kernel hyperparameters, $\theta$, are fixed.
The kernel hyperparameters include the choice of kernel function and its correlation length $\rho$.
We also introduce $\mathbf{z}$ as the inferred parameters of the GP mean-subtracted log-rates at the inducing points and background template normalizations.
Finally, $\phi$ is the set of variational parameters; we take $q_\phi$ to be a multivariate Gaussian.
We maximize the ELBO jointly over $\phi$ and $m_0$.
For $\phi$, this improves our approximation of the joint posterior.
The constant $m_0$ is treated as a point estimate fixed at the value which maximizes the ELBO.
(iii) Lastly, to compute the ELBO in practice, we estimate it using Monte Carlo sampling from $q_\phi$.
Stochastic gradient ascent with the Adam optimizer~\cite{Kingma:2014vow} is used to maximize the ELBO and obtain the approximate joint posterior on the GP and template normalizations.
The output of this procedure is a posterior on the normalizations for all background templates and one new template whose spatial morphology is determined by the GP.
The pixel-wise median rate over 1,000 posterior samples is shown in Figs.~\ref{fig:gp_dm_spec} and~\ref{fig:bubbles_modulation}.

\bibliographystyle{apsrev4-1}
\bibliography{refs}

\end{document}